%% file: main.tex
\input{preamble.tex}

\input{macros.tex}

\begin{document}

\title{
{Geometry-Informed Digital Twins for Reliable Wireless Environment Statistics}
\thanks{
Robin J. Williams and Mahmoud Saad Abouamer contributed equally to this work. \\
Robin J. Williams (rjw@es.aau.dk), Mahmoud Saad Abouamer (mahmoudabo@es.aau.dk) and Petar Popovski (petarp@es.aau.dk) are with the Department of Electronic Systems, Aalborg University, Denmark.  Jakob Hoydis is with NVIDIA Corporation, 92400 Courbevoie, France
(jhoydis@nvidia.com).\\
This work was supported by the Villum Investigator Grant ``WATER" from the Velux Foundation, Denmark. \\
{Early results of this work were presented in IEEE ICC Workshop on Data Driven and AI Enabled
Digital Twin Networks and Applications (TwinNetApp), 2026 \cite{ICC_WKSHP_Paper}.}
    }}

\author{\IEEEauthorblockN{Robin J. Williams,~\IEEEmembership{Member,~IEEE}, Mahmoud Saad Abouamer,~\IEEEmembership{Member,~IEEE}, Jakob Hoydis,~\IEEEmembership{Fellow,~IEEE},  Petar Popovski,~\IEEEmembership{Fellow,~IEEE}}}

\maketitle

\begin{abstract}
High reliability guarantees for wireless communication necessitate many samples to capture channel statistics accurately. With limited samples, accurate prediction requires exploiting spatial correlation by combining information from multiple measurement locations. This is traditionally done through distance-based spatial prediction, but such an approach cannot account for the site-specific and non-isotropic spatial correlation structure of a given propagation environment. Growing computational capabilities support the use of ray tracing digital twins, where the key ingredient is twin calibration through material specification. This paper circumvents this requirement by using an uncalibrated, geometry-based digital twin to generate low-fidelity predictions, which are then fused with sparse physical measurements through an autoregressive multi-fidelity Gaussian process. The resulting posterior defines a digital twin that embodies both prediction and uncertainty quantification. The utility of this approach is demonstrated through measurement strategies that adapt probing locations to the target task, such as data-rate selection or quantifying the probability of violating the reliability requirement. Experiments with real-world measurements show that the proposed framework offers \reww{a more than} $50$\% reduction in prediction errors \reww{relative} to measurement-only benchmarks, while approaching the \reww{performance of the} oracle benchmark. Overall, the presented method accurately captures wireless statistics at a given site with only a few targeted measurements.
\end{abstract}

\begin{IEEEkeywords}
Digital twin, Multi-fidelity Gaussian process, Wireless channel prediction, Measurement selection, Geometry-informed learning, URLLC
\end{IEEEkeywords}

\input{intro}

\input{system_model_scenario}
\input{problem_design_objective}
\input{MF_GP_section_new}
\input{optimized_probing}

\input{numerical_results}

\section{Conclusion and Future Work}\label{sec:conclusion}

This work investigated reliability-aware prediction of wireless channel statistics under limited measurement budgets. Rather than relying on measurement-only radio maps or fully calibrated ray-tracing models, we developed a geometry-informed statistical wireless digital twin framework that combines geometric structure with physical measurements. An uncalibrated digital twin of the wireless propagation environment provides low-fidelity geometry-derived predictions, while sparse physical measurements correct these predictions through an autoregressive multi-fidelity Gaussian process model. The resulting posterior representation forms an uncertainty-aware statistical twin of reliability-relevant channel quantities, enabling sample-efficient prediction while accounting for limited measurements and mismatch between the uncalibrated twin and the physical environment.

Experimental results with real wireless measurements demonstrated improved channel-power quantile prediction over measurement-only Gaussian process radio-map benchmarks, especially in sparse sampling regimes. We further showed that the same posterior representation supports downstream communication decisions, including reliability-aware rate selection under meta-probability constraints and task-aware measurement selection. In particular, prediction gains translated into reduced rate loss relative to an oracle channel-knowledge benchmark, tighter control of outage meta-probability, and improved network utility when measurements were selected according to the final communication objective.

\rew{Several directions remain for future work. Validation across sites and deployment conditions, including imperfect receiver location information, is needed to establish prediction accuracy, reliability, and measurement requirements beyond the present single-site study. The framework can be reused, but new layouts require updated scene geometry, transmitter settings, receiver locations, and ray-tracing ensembles. The material prior $p_\beta(\veci{\beta})$ could be designed to reflect available site information, while physical measurements are needed to refit the upper-layer parameters and independently evaluate performance.

The present offline, static evaluation does not establish continuous synchronization or temporal tracking. Online operation could reuse the environmental twin, lower-layer prior, and hyperparameters while updating the posterior with fresh measurements. Time-indexed measurements before and after environmental changes, including moving blockers, should assess channel-power log-quantile errors, uncertainty calibration, acquisition and update latency, and policies for refreshing or discounting outdated observations. Substantial geometric changes may require scene updates because the current material prior represents uncertainty within a fixed geometry. The scene parameter prior $p_\beta(\veci{\beta})$ should be extended to include scene geometry, both mobile and static.

Possible extensions include temporal adaptation with time-varying traffic, scheduling, and beam management in a closed-loop digital twin network which jointly optimizes measurement, prediction, and communication decisions.}

\bibliographystyle{IEEEtran}
\bibliography{references.bib}

\end{document}

%% file: preamble.tex
\documentclass[10pt,journal]{IEEEtran}

\IEEEoverridecommandlockouts 

\makeatletter
\let\NAT@parse\undefined
\makeatother

\usepackage{amsmath,amssymb,amsfonts,amsthm,commath,esint}
\usepackage{bm} 
\usepackage[numbers,sort&compress]{natbib}

\usepackage{mathtools}
\usepackage{multirow}
\usepackage{physics} 
\usepackage{color} 
\usepackage[table]{xcolor} 
\usepackage{makecell}
\usepackage{dblfloatfix}

    \DeclareFontFamily{U}{wncy}{}
    \DeclareFontShape{U}{wncy}{m}{n}{<->wncyr10}{}
    \DeclareSymbolFont{mcy}{U}{wncy}{m}{n}
    \DeclareMathSymbol{\Sh}{\mathord}{mcy}{"58} 

\usepackage{glossaries}  
\input{acronyms}

\usepackage{graphicx}  
\usepackage{enumitem}  
\usepackage{optidef} 
\usepackage{mleftright}
\usepackage{cuted}
\usepackage{algorithm2e}
\usepackage{microtype}
\usepackage[binary-units, per-mode=power]{siunitx}
\usepackage{ifthen} 
\usepackage{float}
\usepackage{optidef}
\newcommand{\mathbbm}[1]{\text{\usefont{U}{bbm}{m}{n}#1}} 
\usepackage{soul}
\SetKwInput{kwInit}{Initialization}

\ifCLASSOPTIONcompsoc
    \usepackage[caption=false, font=normalsize, labelfont=sf, textfont=sf]{subfig}
\else
\usepackage[caption=false, font=footnotesize]{subfig}
\fi

\makeatletter
\def\blfootnote{\xdef\@thefnmark{}\@footnotetext}
\makeatother


%% file: acronyms.tex
\setacronymstyle{long-short}

\newacronym{bs}{BS}{base station}
\newacronym{ap}{AP}{access point}
\newacronym{dft}{DFT}{discrete Fourier transform}
\newacronym{dtft}{DTFT}{discrete-time Fourier transform}
\newacronym{ue}{UE}{user equipment}
\newacronym{rf}{RF}{radio-frequency}
\newacronym{los}{LoS}{Line of sight}
\newacronym{mmse}{MMSE}{minimum mean squared error}
\newacronym{nmse}{NMSE}{normalized mean squared error}
\newacronym{lmmse}{LMMSE}{linear minimum mean squared error}
\newacronym{mse}{MSE}{mean squared error}
\newacronym{sinr}{SINR}{signal-to-interference-plus-noise ratio}
\newacronym{snr}{SNR}{signal-to-noise ratio}
\newacronym{csi}{CSI}{channel state information}

\newacronym{rmse}{RMSE}{root-mean-squared-error}
\newacronym{osm}{OSM}{OpenStreetMap}
\newacronym{dt}{DT}{digital twin}
\newacronym[longplural={Gaussian processes}]{gp}{GP}{Gaussian process}
\newacronym[longplural={multi-fidelity Gaussian processes}]
  {mf-gp}
  {MF-GP}
  {multi-fidelity Gaussian process}
\newacronym{cdf}{CDF}{cumulative distribution function}
\newacronym{urllc}{URLLC}{ultra-reliable low latency communication}

\newacronym{rbf}{RBF}{radial basis function}

%% file: macros.tex
\newcommand{\p}[1]{\left(#1\right)}
\newcommand{\br}[1]{\left[#1\right]}

\renewcommand{\vec}[1]{\mathbf{\lowercase{#1}}}
\newcommand{\bvec}[1]{\bar{\mathbf{\lowercase{#1}}}}
\newcommand{\hvec}[1]{\hat{\mathbf{\lowercase{#1}}}}

\newcommand{\mat}[1]{\mathbf{\uppercase{#1}}}

\newcommand{\mati}[1]{\pmb{\uppercase{#1}}}
\newcommand{\eye}{\mat{I}}
\newcommand{\veci}[1]{\pmb{\lowercase{#1}}}

\newcommand{\floor}[1]{\left\lfloor #1 \right\rfloor}

\newcommand{\e}[1]{\mathrm{e}^{#1}}

\newcommand{\Aver}[2]{%
  \ensuremath{%
    \mathbb{E}_{#1}\!\left[%
      #2%
    \right]%
  }%
}

\makeatletter
\newcommand*\dotp{\mathpalette\dotp@{.5}}
\newcommand*\dotp@[2]{\mathbin{\vcenter{\hbox{\scalebox{#2}{$\m@th#1\bullet$}}}}}
\makeatother

\newcommand{\rew}[1]{{{#1}}}
\newcommand{\reww}[1]{{{#1}}}

\definecolor{purple}{rgb}{0.63, 0.13, 0.49}
\definecolor{sepia}{rgb}{0.44, 0.26, 0.08}
\definecolor{pink}{rgb}{1, 0.41, 0.79}
\definecolor{dkgreen}{rgb}{0, 0.39, 0}
\definecolor{blue}{rgb}{0.0, 0.0, 1.0}

%% file: intro.tex
\section{Introduction}\label{sec:introduction}

The availability of accurate wireless channel statistics is essential in reliability-constrained wireless systems, where performance is governed by rare channel events rather than average behavior \cite{URLLC_tails_mag, URLLC_general}. Low-latency reliable communication, including \gls{urllc} as an important motivating example \cite{URLLC_CNT_magazine,URLLC_1}, exposes this challenge clearly: reliability-aware decisions require information about the lower tail of the channel distribution, while practical latency and overhead constraints limit channel acquisition and feedback.

Consequently, reliable wireless systems cannot rely on dense channel probing or purely reactive adaptation to instantaneous measurements, since frequent sampling incurs overhead and rare-event statistics cannot be learned reliably from a small number of local observations. 

\begin{figure}
    \centering
    \includegraphics[width=\linewidth]{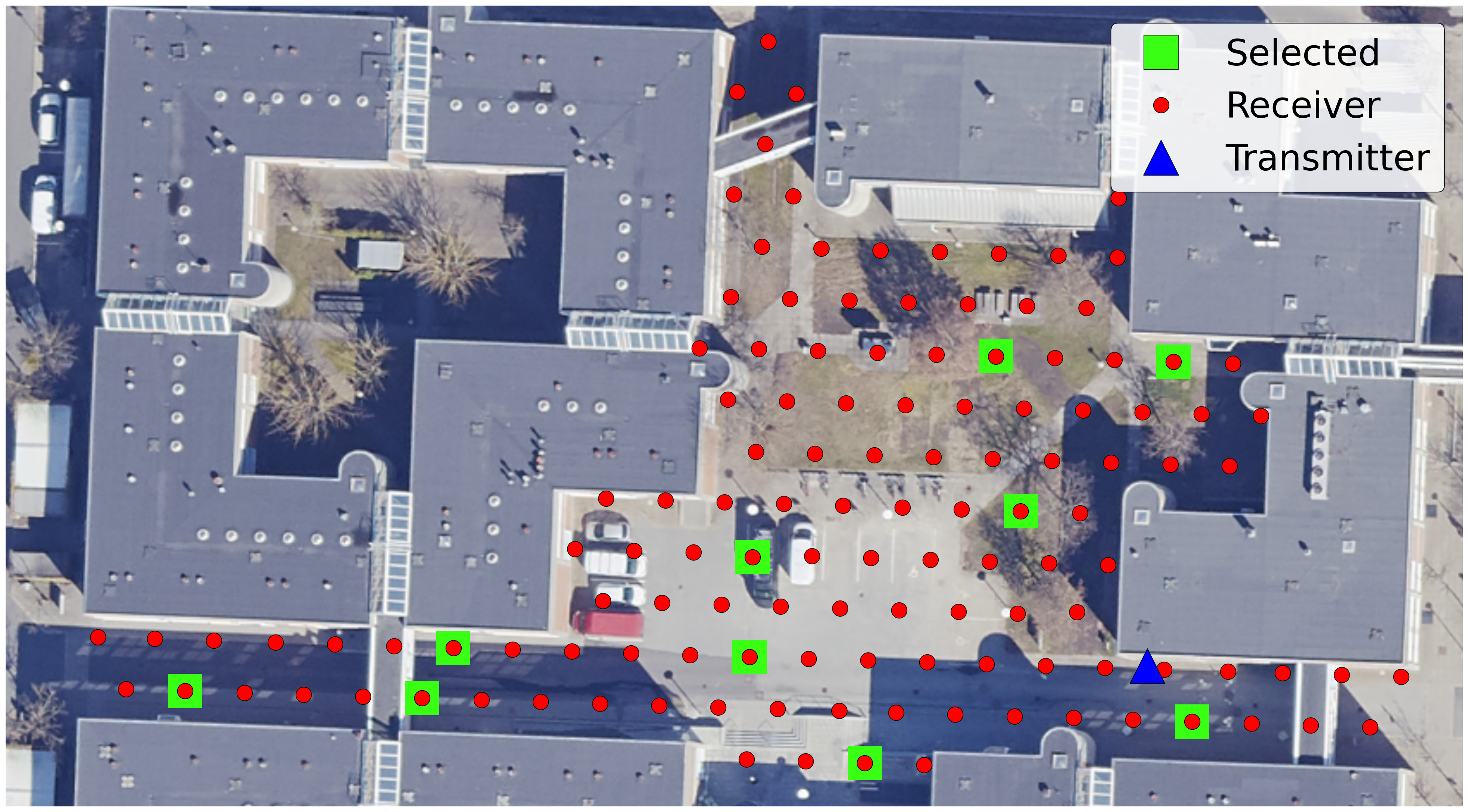}
\caption{Site-specific measurement layout at Aalborg University (AAU). The blue triangle denotes the transmitter, red dots indicate candidate receiver locations, and green squares indicate an example selected probing subset. Measurements from selected locations are used to predict lower-tail channel statistics across the receiver set and support reliability-aware rate selection. Details of the measurement campaign are given in Sec.~\ref{sec:measData}. Satellite photo from \cite{skraaFoto}.}
    \label{fig:intro_selection}
\end{figure}

These constraints motivate channel prediction schemes that infer reliability-relevant channel behavior beyond directly observed locations. In particular, spatial transfer of channel information provides a structured means of leveraging limited measurements to support reliability-aware decisions without continuous probing \cite{radio_map_pathloss, GP_radio_map_1}.

Achieving this requires channel representations that are both spatially predictable and informative for reliability. Instantaneous channel state information decorrelates over a few wavelengths due to small-scale fading and is therefore difficult to extrapolate spatially \cite{GP_radio_map_4}. In contrast, large-scale quantities such as pathloss, commonly used in coverage prediction maps \cite{radio_map_pathloss}, are spatially smooth but provide limited insight into reliability-critical tail behavior. In reliability-aware operation, these tail statistics must often be inferred from limited channel samples, making modeling of statistical uncertainty essential.

{Fig.~\ref{fig:intro_selection} illustrates the setting considered in this paper: a transmitter serves users across a site-specific wireless environment, while only a limited subset of receiver locations can be physically measured. This setting raises three coupled questions. First, what is the channel-power level that is crossed with probability $\epsilon$ at each location, i.e., the lower-tail statistic that characterizes rare channel events? Second, how should the transmission rate be selected so that the outage probability remains below a target level $\epsilon$? Third, under a fixed measurement budget, which locations should be probed so that the resulting predictions support the intended communication objective?
}
\subsection{Related Work}
The meta-probability framework of \cite{meta_probability_OG} expresses reliability through confidence guarantees on the lower tail of the channel power distribution rather than through instantaneous channel realizations. Such statistics can support reliability-aware resource allocation, including rate selection under outage constraints. This motivates modeling spatial channel statistics as the primary quantity of interest. Statistical radio maps, as developed in \cite{GP_radio_map_1,GP_radio_map_2}, support this approach by learning location-dependent statistics such as fading quantiles, enabling spatial interpolation from sparse measurements while providing uncertainty quantification for reliability-aware adaptation. However, these approaches typically rely solely on measurement data and do not explicitly incorporate geometric information about the propagation environment.

A complementary line of work incorporates geometric and physical knowledge through digital twins of the wireless propagation environment. These environmental twins are constructed from site-specific geometry, including buildings, materials, and objects, and are commonly used with ray tracing-based propagation simulation. The resulting digital-twin-based models have been used for tasks such as channel compression, beam prediction, and localization \cite{DT_DL_CSI_compression_1,DT_DL_CSI_compression_2,DT_subspace_prediction,AK_DT_localization,AK_beam_prediction}.

Differentiable ray tracing frameworks, such as \reww{Sionna RT} \cite{Sionna_Intro,Sionna_Intro_Journal}, enable gradient-based calibration of electromagnetic material properties, allowing simulated channel responses to be aligned with measurements through data-driven optimization. Subsequent work has demonstrated phase-error-aware calibration using large measurement campaigns \cite{Calibration_Advance} and calibration of \reww{digital twin} for direct channel prediction \cite{DRT_AK}. However, ray tracing-based prediction remains tightly coupled to the accuracy of calibrated material and propagation parameters.

In dynamic environments, changes in blockages, materials, or object configurations can degrade calibration accuracy and require repeated recalibration, making high-fidelity environmental twins computationally demanding and measurement-intensive. Existing approaches therefore face a tradeoff: measurement-driven statistical maps provide uncertainty quantification but may require many samples, while calibrated geometry-based models improve site specificity but are costly to maintain. This leaves open how to use imperfect geometric information for reliability-aware channel-statistic prediction without relying on dense measurements or fully calibrated environmental twins.

These limitations motivate a framework that treats geometry-derived predictions neither as ground truth nor as hand-crafted features, but as imperfect side information for channel modeling. In this work, uncalibrated environmental-twin outputs are used as a low-fidelity description of spatial propagation structure, while sparse physical measurements provide the high-fidelity correction needed to account for site-specific mismatch. This perspective calls for a probabilistic fusion model that can learn the relationship between these information sources, propagate uncertainty in the resulting channel-statistic predictions, and support measurement selection and reliability-aware decisions. We develop this framework using an autoregressive multi-fidelity Gaussian process model \cite{kennedy_predicting_2000,le_gratiet_recursive_2014,perdikaris_nonlinear_2017}.

\subsection{Contributions}

Against this background, we propose a geometry-informed statistical wireless digital twin framework for reliability-aware channel-statistic prediction under limited measurement budgets. The framework treats a fixed, uncalibrated digital twin of the wireless propagation environment as an imperfect low-fidelity source of geometric information, and fuses its predictions with sparse physical measurements to construct an uncertainty-aware statistical twin of reliability-relevant channel quantities. Importantly, we do not update or calibrate the environmental twin itself. Instead, measurements correct the posterior distribution of the target channel statistic. This creates a practical measurement-feedback loop at the statistical-twin level: the posterior uncertainty guides which physical measurements are most valuable, and the acquired measurements refine the statistical twin used for prediction and reliability-aware rate selection. This posterior representation supports task-aware measurement selection strategies that depend on the downstream communication objective. 
\rew{In this framework, a broad diffuse prior is placed upon the ray tracer inputs, and a prior is computed for the target metric. The ray tracer derived prior describes a range of different realizations, allowing reuse of the same prior statistics as fresh measurements become available. Repeated measurements can therefore support adaptation of the predicted channel statistics to current conditions. The present experiments evaluate measurement selection and posterior refinement using an offline dataset. Continuous tracking of environmental changes is left for future work.}

We summarize the contributions and key findings as follows:
\begin{itemize}

\item  We develop a geometry-informed statistical wireless digital twin framework based on \reww{\gls{mf-gp}}. The framework fuses sparse physical channel measurements with low-fidelity predictions obtained from an uncalibrated digital twin of the wireless propagation environment, constructed from publicly available map data without material calibration. This enables site-specific geometric structure to be incorporated while anchoring predictions to physical observations.

\item We formulate the fusion between environmental-twin predictions and physical measurements as an autoregressive \gls{mf-gp} model. The model provides probabilistic predictions of reliability-relevant spatial channel statistics and explicitly quantifies uncertainty caused by limited measurements and mismatch between the uncalibrated twin and the physical environment.

 \item We develop task-aware measurement selection strategies using the posterior distribution of the statistical twin. We first adopt a mutual information-based strategy for improving channel-statistic prediction under limited measurement budgets. We then develop a task-specific strategy tailored to reliability-aware rate selection. This shows that measurement locations should be selected according to the downstream communication objective rather than only prediction accuracy.

\item We validate the proposed framework using real-world wireless measurements in a site-specific environment. Results show improved channel-power quantile prediction over measurement-only \gls{gp} radio-map benchmarks, with up to a $4.5$~dB reduction in root-mean-squared-error (RMSE) at low measurement budgets. For reliability-aware rate selection, the proposed statistical twin reduces the rate loss relative to an oracle channel-knowledge benchmark and achieves tighter control of outage meta-probability than measurement-only alternatives. We further show that task-aware measurement selection improves network utility compared with objective-agnostic sampling, highlighting the importance of aligning data acquisition with the final communication decision.

\end{itemize}

\subsubsection*{A note on the relation to prior work}
{Our earlier work \cite{GP_radio_map_5} incorporated uncalibrated environmental-twin-derived features into radio maps and showed gains over geometry-unaware approaches. However, this feature-based integration did not provide a unified probabilistic model, explicitly quantify uncertainty from digital-twin mismatch, or support task-aware measurement selection and uncertainty-aware refinement of spatial channel statistics. A preliminary workshop version of the probabilistic approach appeared in \cite{ICC_WKSHP_Paper} using simulation-based evaluation. The present paper addresses the limitations of these prior formulations in experimental settings by developing an \gls{mf-gp}-based statistical twin, validating it with physical measurements, and using posterior uncertainty for task-aware measurement selection and reliability-aware rate selection.}

\subsubsection*{Organization}
Sec. \ref{sec:system_model} introduces the system model and the rate-selection problem. Sec. \ref{sec:Problem Statement} describes the problem statement and the system design objectives. Sec. \ref{sec: MF-GP-section} describes the proposed \gls{mf-gp} scheme, utilizing the digital twin as the lower layer of the \gls{mf-gp}. Sec. \ref{sec:selection} describes how the digital twin is used for principled measurement design. Sec. \ref{sec:simulation} validates the proposed scheme using \reww{real-world} measurement data, and Sec. \ref{sec:conclusion} concludes the paper.
\subsubsection*{Notation} 
Matrices are denoted with bold uppercase symbols, $\mat{X}$, vectors are bold lowercase symbols, $\vec{x}$, sets are uppercase calligraphic symbols, $\mathcal{X}$. $\Pr\p{Y}$ is the probability of $Y$. $\floor{\cdot}$ is the floor operator, $\Aver{}{Y}$ is the expectation of $Y$, $\abs{\mathcal{X}}$ is the cardinality of $\mathcal{X}$, and $\det{\mat{X}}$ is the determinant of $\mat{X}$.
For a set $\mathcal{X} = \{x_i\}_{i=1}^{|\mathcal{X}|}$, we define the vector $m(\mathcal{X}) \in \mathbb{R}^{|\mathcal{X}|}$ with entries $[m(\mathcal{X})]_i = m(x_i)$. Similarly, for sets $\mathcal{X}$ and $\mathcal{Y}$, the matrix $k(\mathcal{X}, \mathcal{Y}) \in \mathbb{R}^{|\mathcal{X}| \times |\mathcal{Y}|}$ is defined by $[k(\mathcal{X}, \mathcal{Y})]_{ij} = k(x_i, y_j)$.

%% file: system_model_scenario.tex
\section{System Model {and Reliability-Aware Rate Selection}}
\label{sec:system_model}

We consider a downlink wireless system where an \gls{ap} located at $\vec{x}_{\mathrm{AP}} \in \mathbb{R}^3$ serves single-antenna users within a service region $\mathcal{R} \subseteq \mathbb{R}^3$. {Fig.~\ref{fig:intro_selection}} illustrates a site-specific instance based on a measurement campaign conducted at Aalborg University (AAU), originally reported in \cite{GP_radio_map_2} and used for the experimental evaluation in this paper.

The signal received by a user at location $\vec{x}\in \mathcal{R}$ is
\begin{align}
y = \sqrt{P_{\mathrm{tx}}}\, h(\vec{x})\, s + n ,
\end{align}
where $s \in \mathbb{C}$ is a zero-mean unit-power symbol, $P_{\mathrm{tx}} \geq 0$ is the transmit power, $h(\vec{x}) \in \mathbb{C}$ denotes a {random channel realization} at location $\vec{x}$, and $n \sim \mathcal{CN}(0,\sigma_n^2)$ is additive white Gaussian noise. The randomness in $h\p{\vec{x}}$ exists in part due to treating the location $\vec{x}$ as a nominal location, allowing wavelength scale variations in the vicinity of $\vec{x}$. This implies that different small-scale fading realizations are observed under the same location. Let $p(\vec{x}) = |h(\vec{x})|^2$ denote the channel power. The instantaneous SNR at location $\vec{x}$ is
\begin{align}
\gamma(\vec{x}) = \frac{P_{\mathrm{tx}} p(\vec{x})}{\sigma_n^2}.
\end{align}
Communication fails and outages occur when the data rate exceeds the channel capacity. Since instantaneous channel state information is not available for rate selection, the transmitter selects a rate based on the channel statistics, rather than on a realized value of $h(\vec{x})$. For a selected rate $R(\vec{x})$, the outage probability is given as
\begin{align}
    \zeta(\vec{x}) \triangleq 
    \Pr\!\left(
    \log_2\!\left(1 + \frac{P_{\mathrm{tx}} p(\vec{x})}{\sigma_n^2}\right)
    < R(\vec{x})
    \right),
\end{align}
{where the probability is taken over the channel randomness at location $\vec{x}$.}

{To connect outage probability with channel statistics, define the lower $\epsilon$-quantile of the channel power as}
\begin{align}
p_\epsilon(\vec{x}) \triangleq 
\sup \left\{ t \in \mathbb{R}_+ \,\big|\, 
\Pr\!\left( p(\vec{x}) \leq t \right) \leq \epsilon 
\right\}.
\end{align}
{Selecting $
R(\vec{x}) \leq 
\log_2\!\left(1 + \frac{P_{\mathrm{tx}} p_\epsilon(\vec{x})}{\sigma_n^2}\right) $
ensures that the outage probability is controlled at level $\epsilon$. Thus, $p_\epsilon(\vec{x})$ captures the lower-tail behavior of the channel power and forms the key statistic for reliability-aware rate selection.}

{In practice, the channel-power quantile $p_\epsilon(\vec{x})$ is unknown and must be inferred from a finite measurement set $\mathcal{D}$. The resulting rate $R(\vec{x}|\mathcal{D})$ is therefore data-dependent and may exceed the unknown $\epsilon$-outage capacity at $\vec{x}$. Following the meta-probability formulation of \cite{meta_probability_OG,GP_radio_map_2}, we control the probability that this data-dependent rate violates the target outage constraint:
\begin{align}
\label{ref: meta prob 1}
\tilde{\zeta}(\vec{x}) \triangleq 
\Pr\!\left( \zeta(\vec{x};R(\vec{x}|\mathcal{D})) > \epsilon \right) \leq \delta,
\end{align}
where $\delta \in (0,1)$ is the allowable probability of violating the outage constraint. The outer probability is taken over the statistical uncertainty induced by finite measurements.}

Equivalently, since the outage constraint is determined by the lower channel-power quantile, \eqref{ref: meta prob 1} can be written as \cite{GP_radio_map_2}
\begin{align}
\label{ref: meta prob 2}
\tilde{\zeta}(\vec{x})
=
\Pr \left(
R(\vec{x}|\mathcal{D})
>
\log_2 \!\left(1 + \frac{P_{\mathrm{tx}} p_\epsilon(\vec{x})}{\sigma_n^2} \right)
\right)
\leq \delta,
\end{align}
{where the probability is taken with respect to the statistical uncertainty in $p_\epsilon(\vec{x})$. Hence, reliability-aware rate selection requires not only estimating $p_\epsilon(\vec{x})$, but also quantifying uncertainty in that estimate.}

{In this paper, we exploit spatial correlation of channel statistics over $\mathcal{R}$ to infer reliability-relevant quantities at unobserved locations under limited measurement budgets. The receiver location $\vec{x}$ is assumed to be known; extending the proposed framework to account for localization uncertainty is an important direction for future work, building on \cite{loc_reliability}, which investigates the relation between localization error and reliability.}

%% file: problem_design_objective.tex
\section{Problem Statement {and Statistical Twin Design Objectives}}
\label{sec:Problem Statement}
\begin{figure}[t]
    \centering  
    \includegraphics[width=1\linewidth]{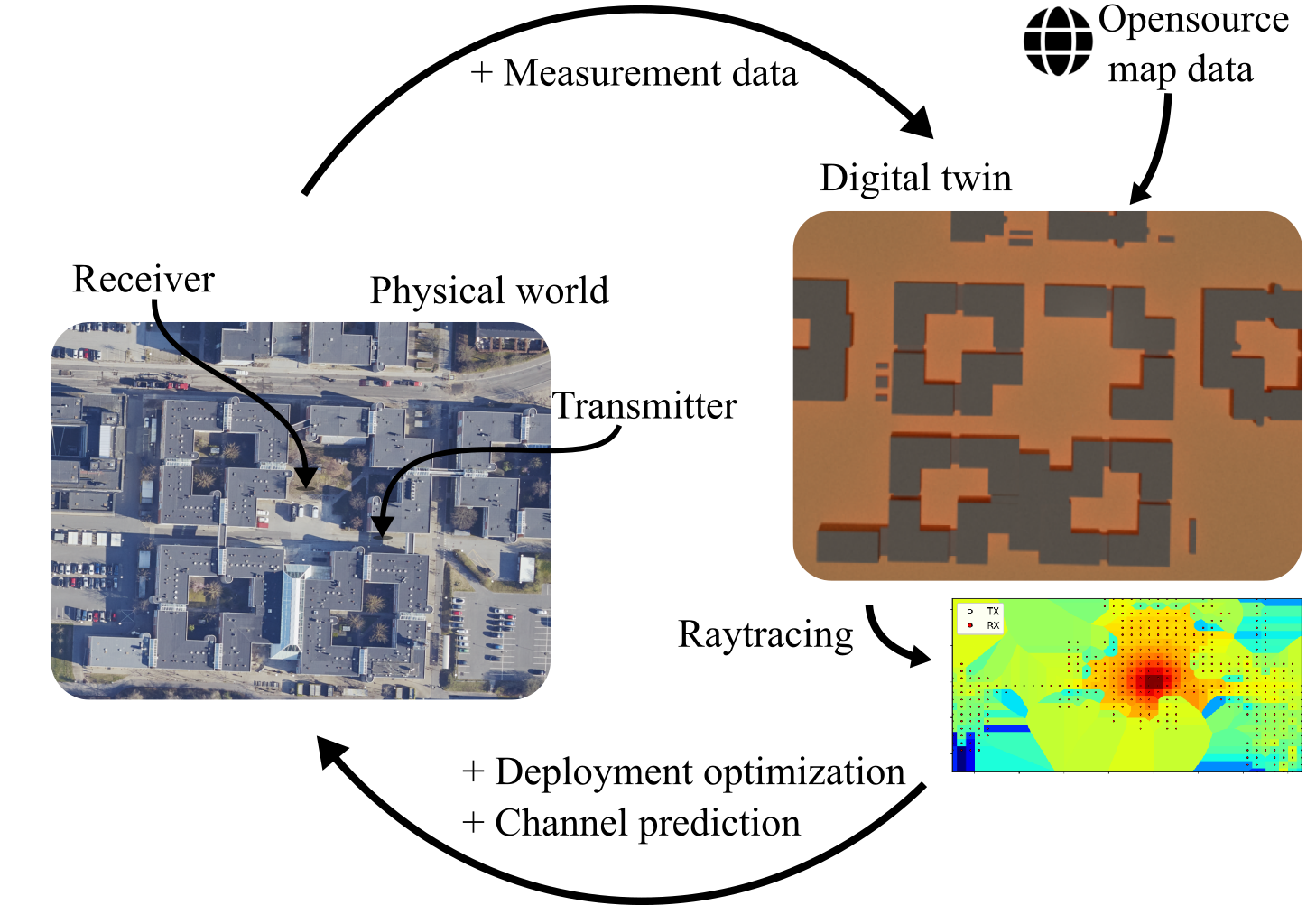}
    \caption{{Illustration of the proposed statistical wireless digital twin framework. A digital twin of the wireless propagation environment is constructed from open-source map data and used with ray tracing to generate low-fidelity geometry-derived predictions. Sparse physical channel measurements are then fused with these predictions through the proposed probabilistic model to support channel-statistic prediction and task-aware measurement selection. Satellite photo from \cite{skraaFoto}}.}
    \label{fig:system_layout}
\end{figure}

We model the reliability-relevant channel statistic $p_\epsilon(\vec{x})$ as a spatial process over $\mathcal{R}$. For numerical stability and consistency with radio-map modeling, we work with an invertible transformation
\begin{align}
\label{transform_stat}
t(\vec{x}) \triangleq g\!\left(p_\epsilon(\vec{x})\right),
\end{align}
so that $p_\epsilon(\vec{x})$ can be recovered from $t(\vec{x})$. In this work, we use the logarithmic transformation $g(\cdot)=10\log_{10}(\cdot)$.

We model the transformed statistic as a Gaussian process,
\begin{align}
t(\vec{x}) \sim \mathcal{GP}\!\left(m(\vec{x}), k(\vec{x},\bar{\vec{x}})\right),
\end{align}
where $m(\vec{x}) = \mathbb{E}[t(\vec{x})]$ is the mean function and
\begin{align}
k(\vec{x},\bar{\vec{x}}) =
\mathbb{E}\!\left[
\left(t(\vec{x})-m(\vec{x})\right)
\left(t(\bar{\vec{x}})-m(\bar{\vec{x}})\right)
\right]
\end{align}
is the covariance function. The choice of $m(\cdot)$ and $k(\cdot,\cdot)$ determines how spatial structure is encoded before measurements are observed.

\subsection{From Gaussian Processes to Finite-Dimensional Inference}
\label{sec:gp_intro}

{By definition, any finite collection of function values from a Gaussian process is jointly Gaussian \cite{Gp_book}.} Thus, for any finite set $\mathcal{V} \subset \mathcal{R}$, the random vector $t(\mathcal{V})$ satisfies
\begin{align}
t(\mathcal{V}) \sim \mathcal{N}\!\left(m(\mathcal{V}), k(\mathcal{V},\mathcal{V})\right).
\end{align}

We define a finite prediction space $\mathcal{X}_{\mathrm{U}} \subset \mathcal{R}$ over the service region. In the site-specific instance shown in {Fig.~\ref{fig:intro_selection}}, this corresponds to the candidate receiver locations indicated by the red dots. The goal is to predict $t(\vec{x})$ for $\vec{x}\in\mathcal{X}_{\mathrm{U}}$ using the \gls{gp} prior and measurements collected at a subset of locations. Let $\mathcal{A}\subseteq\mathcal{X}_{\mathrm{U}}$ denote the observation set. The unobserved locations are denoted by $\mathcal{A}^{\mathrm{c}}=\mathcal{X}_{\mathrm{U}}\setminus\mathcal{A}$.

\subsubsection{Measurements at a subset of locations}

Noisy measurements at locations $\vec{x}\in\mathcal{A}$ yield
\begin{align}
\vec{y}_{\mathcal{A}} = t(\mathcal{A}) + \veci{\eta},
\quad
\veci{\eta}\sim\mathcal{N}(0,\mati{\Sigma}_{\eta}),
\end{align}
where $\mati{\Sigma}_{\eta}$ is diagonal. Since $t(\vec{x})$ is modeled as a \gls{gp}, the measurement vector satisfies
\begin{align}
\label{measurement setup}
\vec{y}_{\mathcal{A}}
\sim 
\mathcal{N}\!\left(
m(\mathcal{A}), 
k(\mathcal{A},\mathcal{A}) + \mati{\Sigma}_{\eta}
\right).
\end{align}

\subsubsection{Prediction at unsampled locations}
\label{sec:pred_dist}

Given the dataset $\mathcal{D}_{\mathcal{A}}=\{\mathcal{A},\vec{y}_{\mathcal{A}}\}$, the posterior latent field remains a Gaussian process \cite{Gp_book},
\begin{align}
    t^*(\cdot) \sim \mathcal{GP}\!\left(m^*(\cdot), k^*(\cdot,\cdot)\right),
\end{align}
with predictive mean and covariance
\begin{align}
\begin{split}
m^*(\vec{x})  =\;& m(\vec{x}) 
+ k(\vec{x}, \mathcal{A})
\left(k(\mathcal{A}, \mathcal{A}) + \mati{\Sigma}_{\eta} \right)^{-1} \\
&\times \left(\vec{y}_{\mathcal{A}} - m(\mathcal{A})\right),
\end{split}
\label{eq:predMean_0}
\\
\begin{split}
k^*(\vec{x}, \bar{\vec{x}}) =\;& k(\vec{x}, \bar{\vec{x}}) 
- k(\vec{x}, \mathcal{A})
\left(k(\mathcal{A}, \mathcal{A}) + \mati{\Sigma}_{\eta} \right)^{-1} \\
&\times k(\mathcal{A}, \bar{\vec{x}}).
\end{split}
\label{eq:predVar_0}
\end{align}
Predictions are understood to be conditioned on $\mathcal{D}_{\mathcal{A}}$, and the conditioning notation is omitted for clarity.

The posterior mean $m^*(\cdot)$ and covariance $k^*(\cdot,\cdot)$ provide both predictions and uncertainty estimates for the transformed channel statistic. Since $t(\vec{x})=10\log_{10}(p_\epsilon(\vec{x}))$, the lower posterior $\delta$-quantile of $t(\vec{x})$ provides a conservative estimate of the channel-power quantile for reliability-aware rate selection. Using the meta-probability expression in~\eqref{ref: meta prob 2}, a rate satisfying~\eqref{ref: meta prob 1} is selected as \cite{GP_radio_map_2,GP_radio_map_5}
\begin{align}
\begin{split}
R(\vec{x}|\mathcal{D}_{\mathcal{A}}) &=
\log_2 \!\Bigg(
1 + \frac{P_{\mathrm{tx}}}{\sigma_n^2} \times \\
&\quad\quad 10^{0.1\left(m^*(\vec{x}) + \sqrt{2k^*(\vec{x},\vec{x})}\,\erf^{-1}(2\delta - 1)\right)}
\Bigg),
\end{split} \label{eqn:rate_selection_top}
\end{align}
where $\erf^{-1}(\cdot)$ is the inverse error function.

\subsubsection{Measurement observations}
\label{sec:measData}

At each location $\vec{x}\in\mathcal{X}_{\mathrm{U}}$, the channel power is observed through $N$ local fading realizations,
\begin{align}
\vec{p}(\vec{x}) =
\begin{bmatrix}
p_1(\vec{x}) & \cdots & p_N(\vec{x})
\end{bmatrix}^{\mathrm{T}} .
\end{align}
These samples are used to form an empirical estimate of the $\epsilon$-quantile of the channel power,
\begin{align}
    \widehat{p}_{\epsilon}(\vec{x}) = p_{(r)}(\vec{x}), 
    \quad r = \lfloor N \epsilon \rfloor,
\end{align}

where $p_{(r)}(\vec{x})$ denotes the $r$-th order statistic of $\vec{p}(\vec{x})$ \cite{GP_radio_map_2}. Applying the transformation $g(\cdot)=10\log_{10}(\cdot)$ gives
\begin{align}
\widehat{q}_{\epsilon}(\vec{x})
=
10 \log_{10}\!\left(\widehat{p}_{\epsilon}(\vec{x})\right),
\label{eq:quantile_compute}
\end{align}
{which is treated as a noisy observation of the latent spatial field
$t(\vec{x})=g(p_\epsilon(\vec{x}))$.\footnote{This follows from standard consistency and asymptotic normality results for empirical quantiles under regularity conditions \cite{GP_radio_map_3}.}} The resulting measurement dataset is
\begin{align}
    \mathcal{D}_{\mathrm{all}}
    =
    \left\{
    \left(\vec{x}_m,\widehat{q}_{\epsilon}(\vec{x}_m)\right)
    \right\}_{m=1}^{|\mathcal{X}_{\mathrm{U}}|}.
\end{align}
A selected subset of this dataset is used as the high-fidelity input to the subsequent digital-twin-aided \gls{gp} inference and measurement-selection stages.

\subsection{Design Objectives}

Having established the \gls{gp} inference framework, we now summarize the two design objectives that guide the proposed statistical twin construction.

\paragraph{Objective \#1 -- Geometry-informed probabilistic modeling}

Standard \gls{gp} radio maps often rely on simple mean functions and stationary covariance kernels \cite{Gp_book}. In wireless environments, however, spatial channel statistics are shaped by geometry, blockages, and dominant propagation paths. The first objective is therefore to incorporate geometry-derived structure from an uncalibrated digital twin of the wireless propagation environment {{without requiring detailed material specification} or calibration, which is commonly needed in ray-tracing-based digital-twin channel modeling \cite{haider2025digital,DRT_AK,Calibration_Advance}.}

This leads to the design question:
\begin{quote}
\emph{How can uncalibrated environmental-twin outputs be incorporated into a probabilistic model for spatial channel statistics while accounting for mismatch with physical measurements?}
\end{quote}

\paragraph{Objective \#2 -- Task-aware measurement selection}
{The observation set $\mathcal{A}$ directly affects the GP posterior uncertainty through the covariance update in \eqref{eq:predVar_0}, making measurement selection central under limited budgets. However, the best locations need not be the same for all objectives: samples that improve global channel-statistic prediction may differ from those most useful for reliability-aware rate selection. This distinction mirrors the motivation in Fig.~\ref{fig:intro_selection}, where measurement locations must be chosen not only to estimate channel statistics across the region, but also to support the intended communication task.}

This leads to the second design question:
\begin{quote}
\emph{How should measurement locations be selected to refine the statistical twin under limited budgets, and how should this selection depend on the downstream communication objective?}
\end{quote}

An overview of this architecture is shown in Fig.~\ref{fig:system_layout}. To address these objectives, the next section develops a digital-twin-aided \gls{mf-gp} framework.

%% file: MF_GP_section_new.tex
\section{{Proposed multi-fidelity Gaussian Process Framework}}\label{sec: MF-GP-section}

In the following, we propose a channel prediction framework, which uses a set of physical measurements, at a sparse set of locations, together with ray traced channels, to predict channel statistics at unobserved locations. This enables reliability-aware rate selection without the overhead of channel state information acquisition. The ray traced channels cannot be used directly for channel prediction, as they are computed using a rough model of the scene with uncalibrated materials. The ray traced channel is however still useful in that it captures large-scale trends, which the proposed framework exploits.

{We construct the statistical wireless twin using a two-layer autoregressive \gls{mf-gp}. The lower layer, denoted by $f_{\mathrm{L}}(\vec{x})$, represents the low-fidelity geometry-derived prediction obtained from the uncalibrated digital twin of the wireless propagation environment. The upper layer, denoted by $f_{\mathrm{U}}(\vec{x})$, represents the latent high-fidelity channel statistic $t(\vec{x})$ defined in \eqref{transform_stat}, which is observed through the noisy empirical quantile measurements described in Sec.~\ref{sec:measData}. The lower layer is evaluated at a set of locations $\mathcal{X}_{\mathrm{L}}$, while high-fidelity measurements are available only at selected locations $\mathcal{A}\subseteq\mathcal{X}_{\mathrm{U}}$. Since the environmental twin can be queried without additional physical measurements, we choose $\mathcal{X}_{\mathrm{U}}\subseteq\mathcal{X}_{\mathrm{L}}$.}

{Low-fidelity observations can be obtained at low cost by querying the uncalibrated environmental twin across the service region. These observations provide geometric structure for the \gls{mf-gp}, while sparse physical measurements anchor the model to the true channel statistics. By fusing these information sources, the proposed framework reduces the number of physical measurements needed to predict reliability-relevant channel statistics across the domain of interest. The two layers of the \gls{mf-gp} are detailed next.}

\subsection{Lower Layer} 
\label{sec:lowerLayer}

{The uncalibrated digital twin of the wireless propagation environment provides geometry-derived predictions of the transformed channel statistic. For a given position $\vec{x}$ and scene-parameter vector $\veci{\beta}$, the digital twin maps $(\vec{x},\veci{\beta})$ to a predicted channel-power log-quantile. The line-of-sight contribution is deterministic for fixed $(\vec{x},\veci{\beta})$, while non-line-of-sight contributions may exhibit randomness due to the shoot-and-bounce ray-tracing procedure, in which rays are selected randomly. Since the material and propagation parameters are not calibrated, the optimal parameter vector $\veci{\beta}^*$ is unknown.}

We model the {latent digital-twin response} as a low-fidelity Gaussian process,
\begin{align}
    f_{\mathrm{DT}}(\vec{x}, \veci{\beta}) 
    \sim 
    \mathcal{GP}\!\left(
    m_{\mathrm{DT}}(\vec{x}, \veci{\beta}), 
    k_{\mathrm{DT}}(\vec{x}, \veci{\beta}, \bar{\vec{x}}, \bar{\veci{\beta}})
    \right).
\end{align}
{The lower-layer dataset is obtained by querying the digital twin at locations $\mathcal{X}_{\mathrm{L}}$ and scene-parameter samples $\mathcal{B}=\{\veci{\beta}_{1},\ldots,\veci{\beta}_{|\mathcal{B}|}\}$. Modeling the stochasticity of the ray-tracing procedure as additive Gaussian query noise gives} \begin{align}
\mat{Y}_{\mathrm{L}} 
= 
f_{\mathrm{DT}}(\mathcal{X}_{\mathrm{L}},\mathcal{B}) 
+ 
\mat{N}_{\mathrm{L}},
\end{align}
where $\mat{N}_{\mathrm{L}}\in\mathbb{R}^{|\mathcal{X}_{\mathrm{L}}|\times|\mathcal{B}|}$ contains independent zero-mean Gaussian entries with location-dependent variance $\sigma^2_{\mathrm{DT}}(\vec{x})$.

{The variance of the query noise is allowed to vary with location because the effect of random ray selection in the shoot-and-bounce algorithm may differ across receiver positions.} Given the lower-layer dataset
\[
\mathcal{D}_{\mathrm{L}}=\{\mathcal{X}_{\mathrm{L}},\mathcal{B},\mat{Y}_{\mathrm{L}}\},
\]
the predictive distribution of the latent digital-twin response, denoted by $f_{\mathrm{DT}}^*(\vec{x},\veci{\beta})$, is obtained using the GP conditioning procedure in Sec.~\ref{sec:pred_dist}.

{Rather than estimating or calibrating the scene parameters from the sparse physical measurements, we place a prior $p_\beta(\veci{\beta})$ over them and propagate this uncertainty into the lower-layer prediction. This yields the marginalized digital-twin response}
\begin{align}
    \bar{f}_{\mathrm{DT}}^*(\vec{x}) 
    = 
    f_{\mathrm{DT}}^*(\vec{x}, \veci{\beta}),
    \quad 
    {\veci{\beta}\sim p_\beta(\veci{\beta})},
\end{align}
which is generally not Gaussian. To keep the model tractable, we approximate this marginalized process by a moment-matched Gaussian process,
\begin{align}
    f_{\mathrm{L}}(\vec{x}) \sim 
    \mathcal{GP}\!\left(
    m_{\mathrm{L}}(\vec{x}),
    k_{\mathrm{L}}(\vec{x},\bar{\vec{x}})
    \right).
\end{align}

{The moment-matched mean and covariance are
\begin{align}
m_{\mathrm{L}}(\vec{x})
&=
\mathbb{E}_{\veci{\beta}}\!\left[
m_{\mathrm{DT}}^*(\vec{x},\veci{\beta})
\right],
\\
k_{\mathrm{L}}(\vec{x},\bar{\vec{x}})
&=
\mathbb{E}_{\veci{\beta}}\!\left[
k_{\mathrm{DT}}^*(\vec{x},\veci{\beta},\bar{\vec{x}},\veci{\beta})
\right] \nonumber
\\ &+ 
\operatorname{\mathbb{C}ov}_{\veci{\beta}}\!\left[
m_{\mathrm{DT}}^*(\vec{x},\veci{\beta}),
m_{\mathrm{DT}}^*(\bar{\vec{x}},\veci{\beta})
\right].
\end{align}
Where, following the notation of Sec.~\ref{sec:pred_dist}, $m_{\mathrm{DT}}^*\p{\cdot, \cdot}$ and $k_{\mathrm{DT}}^*\p{\cdot,\cdot, \cdot,\cdot}$ are the predictive mean and covariance functions of $f_\text{DT}\p{\cdot, \cdot}$. The same scene-parameter vector $\veci{\beta}$ is used for both locations in the covariance because material and propagation parameters are properties of the environment rather than functions of the receiver position.}

In practice, the functions $m_{\mathrm{DT}}(\cdot,\cdot)$ and $k_{\mathrm{DT}}(\cdot,\cdot,\cdot,\cdot)$ are not known explicitly. We therefore approximate the marginalized lower-layer mean and covariance directly from the queried digital-twin outputs in $\mathcal{D}_{\mathrm{L}}$:
\begin{align}
\hat{m}_{\mathrm{L}}(\vec{x}_i)
&=
\frac{1}{|\mathcal{B}|}
\sum_{u=1}^{|\mathcal{B}|} y_{i,u},
\label{eq:lowerMeanEst}
\\
\hat{k}_{\mathrm{L}}(\vec{x}_i,\vec{x}_j)
&=
\frac{1}{|\mathcal{B}|-1}
\sum_{u=1}^{|\mathcal{B}|}
\left(y_{i,u}-\hat{m}_{\mathrm{L}}(\vec{x}_i)\right)
\left(y_{j,u}-\hat{m}_{\mathrm{L}}(\vec{x}_j)\right),
\label{eq:lowerCovEst}
\end{align}
where $y_{i,u}$ denotes the entry of $\mat{Y}_{\mathrm{L}}$ corresponding to location $\vec{x}_i$ and scene-parameter sample $\veci{\beta}_u$. If the entries of $\mathcal{B}$ are drawn i.i.d. from $p_\beta(\veci{\beta})$, then, as $|\mathcal{B}|\to\infty$, $\hat{m}_{\mathrm{L}}(\vec{x}_i)\to m_{\mathrm{L}}(\vec{x}_i)$ and $\hat{k}_{\mathrm{L}}(\vec{x}_i,\vec{x}_j)\to k_{\mathrm{L}}(\vec{x}_i,\vec{x}_j)+\sigma_{\mathrm{DT}}^2(\vec{x}_i)\delta_{ij}$, where $\delta_{ij}$ is the Kronecker delta. An estimate $\hat{\sigma}_{\mathrm{DT}}^2(\vec{x})$ of the query-noise variance can be computed separately and used to remove the contribution of shoot-and-bounce randomness, as detailed in Sec.~\ref{sec:DT Description}. The resulting lower-layer process is then used as input to the upper-layer model.

\subsection{Upper Layer}
\label{sec:upper_layer_gp}

{The upper layer models the latent high-fidelity channel statistic $t(\vec{x})$ using the lower-layer process as an additional input. Following the autoregressive \gls{mf-gp} formulation,}
\begin{align}
    f_{\mathrm{U}}(\vec{x}) &\sim 
    \mathcal{GP}\!\left(
    m_{\mathrm{U}}(\vec{z}),
    k_{\mathrm{U}}(\vec{z},\bar{\vec{z}})
    \right),
    \label{eq:nonlinear_MF_GP} \\
    \vec{z}^{\mathrm{T}} &=
\begin{bmatrix}
    \vec{x}^{\mathrm{T}} & f_{\mathrm{L}}(\vec{x})
\end{bmatrix}.
\end{align}
{Here, the lower-layer process obtained from the uncalibrated environmental twin provides geometry-derived side information for modeling the high-fidelity statistic.} 
We use a linear autoregressive upper-layer model
\begin{align}
f_{\mathrm{U}}(\vec{x}) = \rho f_{\mathrm{L}}(\vec{x}) + d(\vec{x}),
\end{align}
where $\rho$ is a scaling coefficient and $d(\vec{x})\sim\mathcal{GP}(0,k_d(\vec{x},\bar{\vec{x}}))$ is a discrepancy process independent of $f_{\mathrm{L}}(\vec{x})$. This gives
\begin{align}
m_{\mathrm{U}}(\vec{z}) &= \rho\, m_{\mathrm{L}}(\vec{x}),\\
k_{\mathrm{U}}(\vec{z}, \bar{\vec{z}}) &= \rho^2\, k_{\mathrm{L}}(\vec{x},\bar{\vec{x}}) + k_d(\vec{x},\bar{\vec{x}}),
\end{align}
\reww{assuming independence between the lower-layer and the discrepancy process.}

{The linear model provides a low-complexity correction of the low-fidelity environmental-twin predictions and is well suited to the sparse-measurement regimes considered in this paper.}

\rew{The GP framework provides nonparametric function estimation within the support defined by its mean and covariance. Gaussianity specifies joint distributions of function values, rather than a Gaussian spatial shape. The selected covariance controls which spatial patterns are favored and how observations inform predictions. The linear autoregressive relation restricts cross-fidelity dependence, while $d(\vec{x})$ permits spatial corrections to the scaled lower-layer field. Although the discrepancy kernel is stationary, the complete upper-layer covariance is not. $k_{\mathrm{U}}(\vec{x},\bar{\vec{x}})=\rho^2 k_{\mathrm{L}}(\vec{x},\bar{\vec{x}})+k_d(\vec{x},\bar{\vec{x}})$ retains geometry-derived non-stationarity in $k_{\mathrm{L}}$ when $\rho\ne0$. Nonlinear cross-fidelity mappings, covered as a benchmark in Sec. \ref{sec:benchmarks}, and spatially varying discrepancy kernels are possible extensions left for future work.}

\subsubsection*{Kernel Selection and Hyperparameter Optimization}
\label{sec:hyperparameters}

{We use the Matérn-$3/2$ kernel for the residual spatial covariance term, $k_d(\cdot,\cdot)$, because it allows less smooth spatial variations than the RBF kernel, which is useful for modeling rapid changes in channel-power log-quantiles caused by blockage and local propagation effects. }The Matérn-$3/2$ kernel is given by $k_{\mathrm{Mat\acute{e}rn}}(\vec{x},\bar{\vec{x}})
= s^2 \left(
1+\frac{\sqrt{3}\|\vec{x}-\bar{\vec{x}}\|_2}{\ell}
\right) \e{-\frac{\sqrt{3}\|\vec{x}-\bar{\vec{x}}\|_2}{\ell}},$
where $s$ and $\ell$ are the scale and length-scale hyperparameters, respectively. The hyperparameters, including kernel scale, length scale, the linear scaling coefficient $\rho$, and the observation-noise variance $\sigma_\eta^2$, are selected by maximizing the marginal likelihood of the high-fidelity observations. For a given hyperparameter vector $\veci{\theta}$, the marginal likelihood is $p(\vec{y}_{\mathcal{A}}|\mathcal{D}_{\mathrm{L}},\veci{\theta})
=
\sqrt{(2\pi)^{|\mathcal{A}|}\det(\mat{K})}^{-1}
\e{
-\frac{
(\vec{y}_{\mathcal{A}}-\vec{m})^{\mathrm{T}}
\mat{K}^{-1}
(\vec{y}_{\mathcal{A}}-\vec{m})
}{2}
},$
where $\vec{m}=m_{\mathrm{U}}(\mathcal{A})$ and
$\mat{K}=k_{\mathrm{U}}(\mathcal{A},\mathcal{A})+\sigma_\eta^2\eye$.

%% file: optimized_probing.tex
\section{{Task-Aware Measurement Selection}}
\label{sec:selection}

Before physical measurements are collected, the upper-layer \gls{gp} cannot yet be fully specified because its hyperparameters are learned from measurement data. Measurement selection therefore relies on the lower-layer \gls{gp} induced by the uncalibrated digital twin of the wireless propagation environment. Its mean $m_{\mathrm{L}}(\cdot)$ and covariance $k_{\mathrm{L}}(\cdot,\cdot)$ encode geometry-dependent spatial structure that can guide informative probing. We develop two task-aware criteria: mutual information for channel-statistic prediction and a reliable-rate utility for downstream reliability-aware rate selection.

\subsection{Mutual Information Objective}
\label{sec:Mutual_information_selection}

For prediction-focused probing, we select locations that maximize the mutual information between the selected set and the remaining candidate locations under the lower-layer \gls{gp}:
\begin{align}
\label{eq:MI_obj_revised}
 \mathcal{A}^* = \arg\max_{\mathcal{A}\subseteq\mathcal{X}_{\mathrm{U}},\,|\mathcal{A}|=n} 
 I\!\left(f_{\mathrm{L}}(\mathcal{A}); f_{\mathrm{L}}(\mathcal{A}^{\mathrm{c}})\right).
\end{align} The mutual information is
$I\!\left(f_{\mathrm{L}}(\mathcal{A}); f_{\mathrm{L}}(\mathcal{A}^{\mathrm{c}})\right) = H\!\left(f_{\mathrm{L}}(\mathcal{A}^{\mathrm{c}})\right) - H\!\left(f_{\mathrm{L}}(\mathcal{A}^{\mathrm{c}})\mid f_{\mathrm{L}}(\mathcal{A})\right),$
where $H(\cdot)$ denotes entropy. Thus, the objective selects probing locations that maximally reduce uncertainty over the remaining candidate locations under the lower-layer GP prior. 

The objective in \eqref{eq:MI_obj_revised} follows the GP sensor-placement formulation of \cite{Krause_2008}. For a fixed GP prior, this mutual-information objective is submodular, enabling a greedy algorithm with the standard $(1-e^{-1})$ approximation guarantee under the conditions in \cite{Krause_2008}. In our setting, the fixed prior is the lower-layer GP $f_{\mathrm{L}}(\cdot)$, whose covariance $k_{\mathrm{L}}(\cdot,\cdot)$ is available before physical measurements are collected. This motivates the greedy approximation described next.

\subsubsection{Greedy Approximation Algorithm}

Solving \eqref{eq:MI_obj_revised} exactly requires a combinatorial search over all subsets of $\mathcal{X}_{\mathrm{U}}$ with cardinality $n$. Starting with $\mathcal{A}_0=\emptyset$, at iteration $j$ each candidate location $\tilde{\vec{x}}\in\mathcal{X}_{\mathrm{U}}\setminus\mathcal{A}_{j-1}$ is scored by its marginal information gain,
\begin{align}
\Delta\!\left(\tilde{\vec{x}}\mid\mathcal{A}\right)
=
H\!\left(f_{\mathrm{L}}(\tilde{\vec{x}})\mid f_{\mathrm{L}}(\mathcal{A})\right)
-
H\!\left(f_{\mathrm{L}}(\tilde{\vec{x}})\mid f_{\mathrm{L}}(\bar{\mathcal{A}})\right),
\end{align}
where $\bar{\mathcal{A}}=\mathcal{X}_{\mathrm{U}}\setminus(\mathcal{A}\cup\{\tilde{\vec{x}}\})$. The next probing location is selected as
\begin{align}
\vec{x}^*
=
\arg\max_{\tilde{\vec{x}}\in\mathcal{X}_{\mathrm{U}}\setminus\mathcal{A}_{j-1}}
\Delta\!\left(\tilde{\vec{x}}\mid \mathcal{A}_{j-1}\right).
\label{eq:selection}
\end{align}
The selected set is then updated as $\mathcal{A}_j=\mathcal{A}_{j-1}\cup\{\vec{x}^*\}$.

Under the lower-layer GP, the marginal information gain has the closed-form expression
\begin{align}
\Delta \!\left(\tilde{\vec{x}}\mid \mathcal{A}\right)
= \frac{1}{2}
\log\!\left(
\frac{
\mat{C}_{\tilde{\vec{x}}\tilde{\vec{x}}}
- \mat{C}_{\tilde{\vec{x}}\mathcal{A}}
\mat{C}_{\mathcal{A}\mathcal{A}}^{-1}
\mat{C}_{\mathcal{A}\tilde{\vec{x}}}
}{
\mat{C}_{\tilde{\vec{x}}\tilde{\vec{x}}}
- \mat{C}_{\tilde{\vec{x}}\bar{\mathcal{A}}}
\mat{C}^{-1}_{\bar{\mathcal{A}}\bar{\mathcal{A}}}
\mat{C}_{\bar{\mathcal{A}}\tilde{\vec{x}}}
}
\right),
\end{align}
where $\mat{C}_{\mathcal{I}\mathcal{J}}=k_{\mathrm{L}}(\mathcal{I},\mathcal{J})$ \cite{Krause_2008}. {The numerator is the conditional variance of $f_{\mathrm{L}}(\tilde{\vec{x}})$ given the already selected locations, while the denominator is its conditional variance given the remaining unselected locations. Thus, the greedy rule favors locations that are uncertain given the current selection but informative about the rest of the prediction space.}

\subsection{Reliable-Rate Utility Objective}
\label{sec:reliable_rate_selection}

The downstream communication objective is to select rates that are large while satisfying the target outage constraint. {In the experimental evaluation, performance is measured using the realized outage-weighted network utility over $\mathcal{X}_{\mathrm{U}}$, computed from empirical outage probabilities obtained from the measured channel samples. This utility cannot be optimized directly before probing, since the empirical outage probabilities are unknown. We therefore construct a pre-measurement surrogate that maximizes the sum of predicted reliable rates over $\mathcal{X}_{\mathrm{U}}$.} Reliability is incorporated through the lower posterior $\delta$-quantile of the predicted channel-power quantile, consistent with the rate-selection rule in \eqref{eqn:rate_selection_top}. The realized outage-weighted utility is evaluated in Sec.~\ref{sec:simulation} to assess how well this pre-measurement surrogate translates into reliability-aware network performance.

Unlike the mutual-information criterion, the reliable-rate objective depends on both the posterior covariance and the posterior mean of the predicted log-quantile. Since the posterior mean depends on the measurement outcomes, the objective cannot be evaluated before probing. We therefore optimize its expectation under the digital twin induced prior predictive surrogate for the measurement outcomes

For a candidate probing set $\mathcal{A}$, the expected reliable-rate utility is
\begin{align}
\sum_{\vec{x}\in\mathcal{X}_{\mathrm{U}}}
&\mathbb{E}_{\vec{y}_{\mathcal{A}}}
\!\left[
\log_2 \!\left(
1 + \frac{P_{\mathrm{tx}}}{\sigma_n^2} 10^{Z_{\mathcal{A}}(\vec{x})}
\right)
\right], \label{eq:utility} \\ 
Z_{\mathcal{A}}(\vec{x})
&\triangleq
0.1\left(
m^*_{\mathrm{L},\mathcal{A}}(\vec{x})
+
\sqrt{2 k^*_{\mathrm{L},\mathcal{A}}(\vec{x},\vec{x})}
\erf^{-1}(2\delta-1)
\right), \notag
\end{align}
where the expectation is taken with respect to the {digital twin induced prior predictive surrogate
$\vec{y}_{\mathcal{A}}\sim\mathcal{N}\!\left(m_{\mathrm{L}}(\mathcal{A}),
k_{\mathrm{L}}(\mathcal{A},\mathcal{A})\right)$.
Here, $m^*_{\mathrm{L},\mathcal{A}}(\cdot)$ and $k^*_{\mathrm{L},\mathcal{A}}(\cdot,\cdot)$ are obtained by applying \eqref{eq:predMean_0} and \eqref{eq:predVar_0} to the lower-layer GP using the candidate probing set $\mathcal{A}$.}

\rew{We evaluate the expectation in \eqref{eq:utility} deterministically using Gauss--Hermite quadrature. The posterior variance is independent of $\vec{y}_{\mathcal{A}}$, while the posterior mean is affine in this Gaussian observation vector. Hence, $Z_{\mathcal{A}}(\vec{x})\sim\mathcal{N}\p{\mu_{\mathcal{A}}(\vec{x}),\sigma_{\mathcal{A}}^2(\vec{x})}$, where
\begin{align}
\mu_{\mathcal{A}}(\vec{x})
&=0.1\p{m_{\mathrm{L}}(\vec{x})+\sqrt{2k^*_{\mathrm{L},\mathcal{A}}(\vec{x},\vec{x})}\erf^{-1}(2\delta-1)},\notag\\
\sigma_{\mathcal{A}}^2(\vec{x})
&=0.01\p{k_{\mathrm{L}}(\vec{x},\vec{x})-k^*_{\mathrm{L},\mathcal{A}}(\vec{x},\vec{x})}.\notag
\end{align}
Define $\reww{r}(z)=\log_2\p{1+\frac{P_{\mathrm{tx}}}{\sigma_n^2}10^z}$. With the change of variable $z=\mu_{\mathcal{A}}(\vec{x})+\sqrt{2}\sigma_{\mathcal{A}}(\vec{x})y$, the expected utility at each location becomes
\begin{align}
u_{\mathcal{A}}(\vec{x})
&=\mathbb{E}_{\vec{y}_{\mathcal{A}}}\br{\reww{r}\p{Z_{\mathcal{A}}(\vec{x})}}\notag\\
&=\frac{1}{\sqrt{\pi}}\int_{-\infty}^{\infty}e^{-y^2}
 \reww{r}\p{\sqrt{2}\sigma_{\mathcal{A}}(\vec{x})y+\mu_{\mathcal{A}}(\vec{x})}\,\mathrm{d}y\notag\\
&\approx\frac{1}{\sqrt{\pi}}\sum_{i=1}^{Q}w_i
 \reww{r}\p{\sqrt{2}\sigma_{\mathcal{A}}(\vec{x})\xi_i+\mu_{\mathcal{A}}(\vec{x})}.
\end{align}
The $Q$ nodes $\xi_i$ are the roots of the physicists' Hermite polynomial $H_Q$, and $w_i$ are the corresponding weights for the weight function $e^{-y^2}$. They depend only on $Q$ and are precomputed using NumPy's \texttt{numpy.polynomial.hermite.hermgauss(Q)} routine. We use $Q=16$, whose maximum relative utility error over the transmit-SNR range, $10\log_{10}\p{\frac{P_\text{tx}}{\sigma_n^2}}\in\left[0; 160 \right] \si{\deci\bel}$, is approximately $10^{-8}\%$ relative to a $Q=128$ reference.}

This yields the closed-form pre-measurement utility
\begin{align}
\mathcal{U}_{\mathrm{R}}(\mathcal{A})
&=\sum_{\vec{x}\in\mathcal{X}_{\mathrm{U}}}
\sum_{i=1}^{16} \frac{w_i  \log_2\p{1+\frac{P_{\mathrm{tx}}}{\sigma_n^2}10^{\sqrt{2}\sigma_{\mathcal{A}}(\vec{x})\xi_i+\mu_{\mathcal{A}}(\vec{x})}}}{\sqrt{\pi}}.
\label{eq:rate_aware_utility}
\end{align}

The rate-aware probing set is selected by maximizing this surrogate,
\begin{align}
 \mathcal{A}^*
 =
 \arg\max_{\mathcal{A}\subseteq\mathcal{X}_{\mathrm{U}}}
 \mathcal{U}_{\mathrm{R}}(\mathcal{A}),
 \quad
 \mathrm{s.t.}\ |\mathcal{A}|=n.
\end{align}
{The dependence on $\mathcal{A}$ enters through the posterior variance
$k^*_{\mathrm{L},\mathcal{A}}(\cdot,\cdot)$, which captures how the candidate probing set reduces uncertainty under the digital twin induced lower-layer GP.}

\subsubsection*{Greedy Approximation Algorithm}

Starting with $\mathcal{A}_0=\emptyset$, at iteration $j$ the next probing location is selected as
\begin{align}
 \vec{x}^*
 =
 \arg\max_{\tilde{\vec{x}}\in\mathcal{X}_{\mathrm{U}}\setminus\mathcal{A}_{j-1}}
 \mathcal{U}_{\mathrm{R}}\!\left(\mathcal{A}_{j-1}\cup\{\tilde{\vec{x}}\}\right).
 \label{eq:selectionRate}
\end{align}
The selected set is then updated as
$\mathcal{A}_j=\mathcal{A}_{j-1}\cup\{\vec{x}^*\}$.

{The two greedy procedures yield prediction-focused and rate-aware probing sets, respectively, which are compared in Sec.~\ref{sec:simulation} using both channel-statistic prediction accuracy and reliability-aware rate-selection performance.}

%% file: numerical_results.tex
\section{Experimental results}\label{sec:simulation}

{In this section, we evaluate the proposed \gls{mf-gp} model from Sec.~\ref{sec: MF-GP-section} and the task-aware measurement-selection strategies from Sec.~\ref{sec:selection} in terms of channel-statistic prediction accuracy and reliability-aware rate-selection performance. This evaluation uses the site-specific measurement data described in Sec.~\ref{sec:measurement_dataset}. The construction of the uncalibrated digital twin of the wireless propagation environment is detailed in Sec.~\ref{sec:DT Description}. The results show that incorporating uncalibrated geometry-derived information improves prediction accuracy and reliability-aware performance under limited measurement budgets compared with several benchmark methods.}

\subsection{Measurement Dataset}
\label{sec:measurement_dataset}

\begin{figure}
    \centering
    \includegraphics[trim={8px 0px 8px 8px},clip,width=\linewidth]{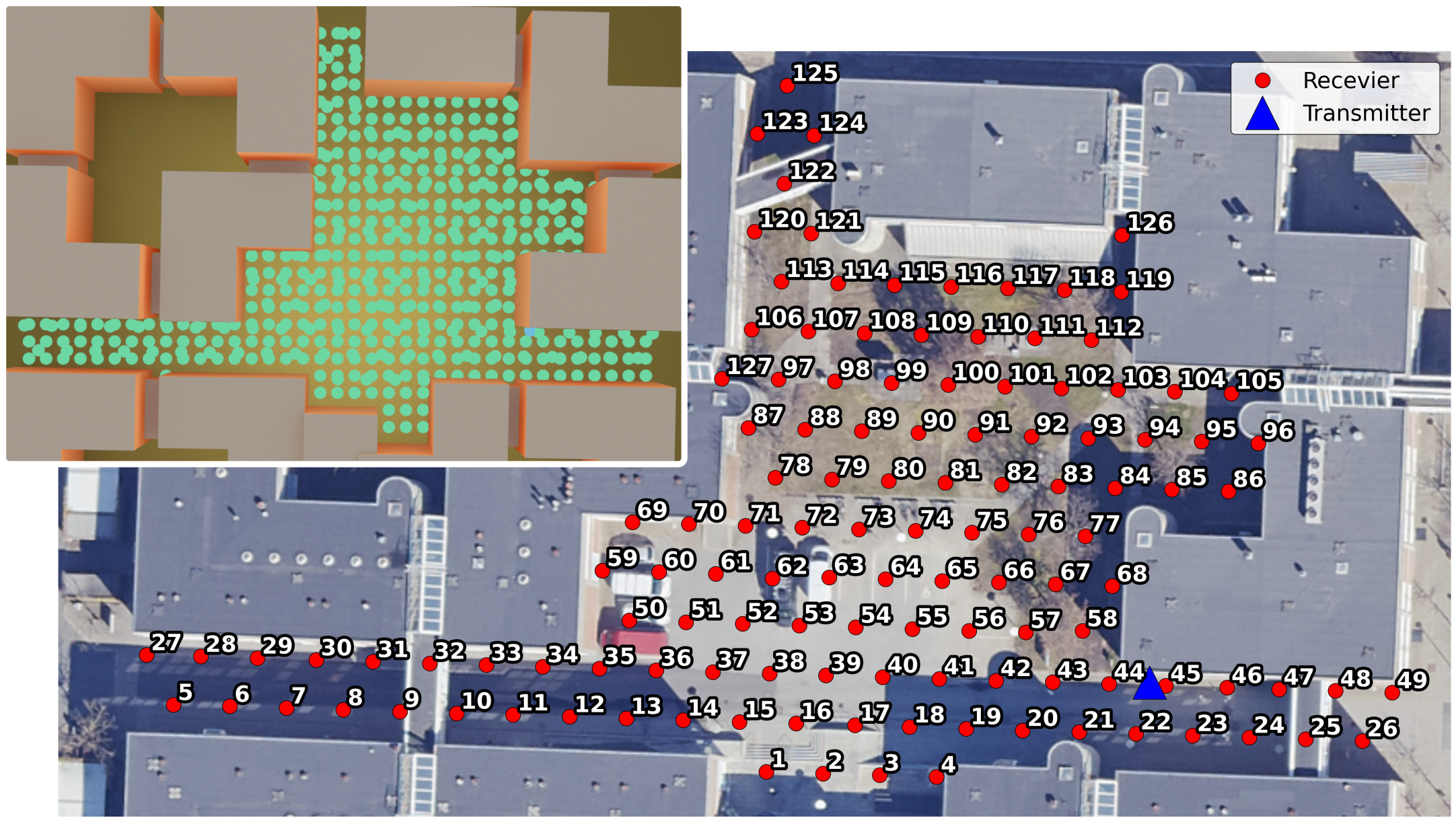}
    \caption{Illustrations of the scene. The bottom right picture shows a satellite photo from \cite{skraaFoto}. The top left shows an illustration of the digital scene used in the ray tracing. Green dots indicate \reww{the simulated receiver locations}, \reww{and the} blue dot indicates \reww{the} transmitter location.}
    \label{fig:scenes}
\end{figure}

{The experimental evaluation uses the measurement campaign detailed in \cite{GP_radio_map_2}. The dataset consists of wideband channel measurements collected over $127$ spatial locations, as illustrated in Fig.~\ref{fig:scenes}. In the campaign, one antenna position is fixed while the other is varied over the measurement grid; in this paper, the resulting location-dependent channel measurements are used to evaluate downlink channel-statistic prediction over the candidate receiver set $\mathcal{X}_{\mathrm{U}}=\{\vec{x}_1,\ldots,\vec{x}_{127}\}$. At each location, the channel is measured over the frequency range \SIrange{2}{10}{\giga\hertz} with \SI{1}{\mega\hertz} frequency spacing, yielding $N=8001$ frequency samples per location.

The channel-power samples available at each location are frequency-domain samples, which are used as local fading realizations following prior statistical radio-map studies using this campaign \cite{GP_radio_map_2}. 
\rew{This approach is further supported by the ray-tracing campaign in \cite{GP_radio_map_5}, which found close agreement between spatial and frequency-based channel-power distributions.} These samples provide empirical estimates of the channel-power quantile at each candidate location. More generally, the proposed framework applies whenever multiple channel-power samples are available to estimate $p_\epsilon(\vec{x})$.

 For each $\vec{x}\in\mathcal{X}_{\mathrm{U}}$, the empirical quantile $\widehat{p}_\epsilon(\vec{x})$ is first obtained from the order statistic of the local channel-power samples, and the empirical log-quantile $\widehat{q}_\epsilon(\vec{x})$ is then computed according to \eqref{eq:quantile_compute}. The resulting log-quantile values form the full offline evaluation dataset, where only the selected probing subset is revealed to the model for training, while the remaining locations are used to evaluate prediction and rate-selection performance.}

\begin{figure}[!t]
    \centering
    \includegraphics[width=\columnwidth]{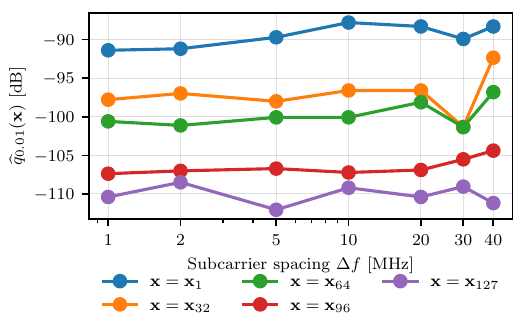}
    \caption{\reww{Empirical $1\%$ channel-power log-quantile $\widehat{q}_{0.01}(\vec{x})$, $\epsilon = 0.01$, versus frequency spacing $\Delta f$ at five receiver locations.}}
    \label{fig:quantile_frequency_subsampling}
\end{figure}

\reww{To investigate the sensitivity of the empirical channel-power log-quantile to the number of fading samples, Fig.~\ref{fig:quantile_frequency_subsampling} shows how the empirical $1\%$ channel-power log-quantile $\widehat{q}_{0.01}(\vec{x})$ as a function of frequency subsampling at five representative receiver locations. The median absolute difference from the full-grid log-quantile across the 127 receiver locations was \SI{0.28}{\decibel} at \SI{2}{\mega\hertz}, \SI{0.54}{\decibel} at \SI{5}{\mega\hertz}, and \SI{1.95}{\decibel} at \SI{40}{\mega\hertz}.
The corresponding 90th percentiles were \SI{0.83}{\decibel}, \SI{1.51}{\decibel}, and \SI{5.15}{\decibel}, respectively.}

\subsection{Digital twin of the wireless channel}
\label{sec:DT Description} 
\input{digital_twin}

\subsection{Evaluation Criteria}

To evaluate the proposed framework across its two operational objectives, we use the following metrics.

\subsubsection{Objective \#1: Quantile Prediction Accuracy}

The first objective is to estimate the spatial channel statistic at unobserved locations $\vec{x}\in\mathcal{A}^{\mathrm{c}}$. We quantify this using the prediction RMSE between the predictive mean $m_{\mathrm{U}}^*(\vec{x})$ of the proposed framework and the empirical log-quantile $\widehat{q}_\epsilon(\vec{x})$:
\begin{equation}
    \text{RMSE}_q = 
    \sqrt{
    \frac{
    \sum_{\vec{x}\in \mathcal{A}^{\mathrm{c}}}
    \left(
    \widehat{q}_\epsilon(\vec{x}) - m_{\mathrm{U}}^*(\vec{x})
    \right)^2
    }{
    \abs{\mathcal{A}^{\mathrm{c}}}
    }
    }.
\end{equation}

\subsubsection{Objective \#2: Reliable Rate Selection}

For reliability-aware communication, accurate channel-statistic prediction should translate into efficient rate selection while satisfying the target outage constraint. We apply the rate-selection rule in \eqref{eqn:rate_selection_top} and evaluate performance using three criteria.

\begin{itemize}
    \item \emph{Rate gap RMSE}: This metric quantifies the gap between the rate selected by an {\emph{oracle}} empirical-quantile benchmark and the rate selected by the proposed scheme:
    \begin{align}
        &\text{RMSE}_R =\\
        &\quad\sqrt{
        \frac{
        \sum_{\vec{x}\in \mathcal{X}_{\mathrm{U}}}
        \left(
        \log_2\!\left(
        1+  \frac{P_{\mathrm{tx}}  \widehat{p}_\epsilon(\vec{x})}{ \sigma^2_{\mathrm{n}}}
        \right)
        - R(\vec{x}|\mathcal{D}_{\mathcal{A}})
        \right)^2
        }{
        \abs{\mathcal{X}_{\mathrm{U}}}
        }
        }.\notag
    \end{align}

    \item \emph{Outage probability}: {To verify whether the selected rates satisfy the reliability constraint, we compute the empirical outage probability $\hat{\zeta}\p{\vec{x}}$, defined as the probability that the selected rate exceeds the instantaneous rate supported by the channel:
    \begin{align}
        \hat{\zeta}\p{\vec{x}} = \frac{1}{N} \sum_{i=1}^{N} \mathbbm{1}\!\left\{ R(\vec{x}|\mathcal{D}_{\mathcal{A}}) > \log_2\!\left(
    1+\frac{P_\text{\reww{{tx}}}p_i(\vec{x})}{\sigma_n^2} \right) \right\}
    \end{align}
    where the sum cycles through $p_i(\vec{x})$ covering the $N=8001$ samples in $\vec{p}(\vec{x})$ introduced in Sec.~\ref{sec:measData}.} {The empirical meta-probability is evaluated from the CDF of $\hat{\zeta}\p{\vec{x}}$ over the evaluated locations. Thus, the meta-probability constraint $\Pr(\hat{\zeta}(\vec{x})>\epsilon)\leq\delta$ is satisfied when the empirical CDF obeys $F_{\hat{\zeta}}(\epsilon)\geq 1-\delta$.}

    \item \emph{Network utility sum rate}: This metric combines selected rate and reliability satisfaction into a system-level utility. The network utility sum rate is given by
    \begin{align}
        U = \sum_{\vec{x} \in\mathcal{X}_{\mathrm{U}}}
        R(\vec{x}|\mathcal{D}_{\mathcal{A}})
        \left(1-\hat{\zeta}(\vec{x})\right)
        w_\epsilon\!\left(\hat{\zeta}(\vec{x})\right),
    \end{align}
    where $ w_\epsilon(x) =
    \begin{cases}
        1, & x \leq \epsilon,\\
        0, & \text{otherwise},
    \end{cases}$ 
    weights the useful rate according to whether the target outage {is satisfied. Prediction and rate-gap RMSE are evaluated over the unobserved set $\mathcal{A}^{\mathrm{c}}$, while the network utility is evaluated over the full candidate set $\mathcal{X}_{\mathrm{U}}$ to represent system-wide performance.}
\end{itemize}

\subsection{Proposed Schemes and Benchmarks} \label{sec:benchmarks}

{We summarize the proposed evaluation pipeline as follows. The lower-layer \gls{gp} is constructed from the uncalibrated digital twin of the wireless propagation environment described in Sec.~\ref{sec:DT Description}. The scene geometry is imported from OpenStreetMap~\cite{OpenStreetMaps}, material parameters are sampled from the prior distribution, and the lower-layer mean and covariance functions are computed according to \eqref{eq:lowerMeanEst} and \eqref{eq:lowerCovEst}. Based on these functions, measurement locations are selected using the criteria in Sec.~\ref{sec:selection}. For a selected observation set $\mathcal{A}$, the corresponding empirical log-quantile observations are revealed from the offline measurement dataset, yielding $\mathcal{D}_{\mathcal{A}}=\{\mathcal{A},\vec{y}_{\mathcal{A}}\}$. This dataset is then used to train the upper-layer \gls{mf-gp} through hyperparameter optimization and to compute the predictive distribution as described in Secs.~\ref{sec:hyperparameters} and~\ref{sec:pred_dist}.}

We evaluate the proposed framework against several benchmarks to quantify the gains from incorporating uncalibrated geometry-derived information and from using task-aware measurement selection.

\subsubsection{Prediction Frameworks}

We compare \reww{five} prediction frameworks that differ in \reww{their} use of geometry-derived information and in model complexity:
\begin{itemize}
    \item \emph{Proposed MF-GP} \textbf{[MF in figures]}: The linear multi-fidelity \gls{gp} framework described in Sec.~\ref{sec:upper_layer_gp}. The lower layer is induced by the uncalibrated environmental digital twin, while the upper layer uses sparse physical measurements to learn a linear correction from the lower-fidelity process to the high-fidelity channel statistic.

    \item {\emph{MF-GP$-k_\text{L}$ benchmark} \textbf{[MF$-\veci{k}_\text{L}$ in figures]}: Uses the linear multi-fidelity \gls{gp} framework described in Sec.~\ref{sec:upper_layer_gp} without the ray traced kernel; $f_\text{U}\p{\vec{x}} \sim \mathcal{GP}\p{\rho m_\text{L}\p{\vec{x}}, k_d\p{\vec{x},\bvec{x}}  }$. This benchmark is included to measure the effect introducing the ray traced kernel $k_\text{L}\p{\vec{x}}$}
    
    \item \rew{\emph{nMF-GP benchmark} \textbf{[nMF-GP in figures]}: Uses the non-linear multi-fidelity \gls{gp} framework of \cite{perdikaris_nonlinear_2017}. This benchmark uses kernel $k_{\mathrm{U}}(\vec{x},\bar{\vec{x}})=k_\rho(\vec{x},\bar{\vec{x}})\mathbb{E}[k_f(f_{\mathrm{L}}(\vec{x}),f_{\mathrm{L}}(\bar{\vec{x}}))]+k_d(\vec{x},\bar{\vec{x}})$, where $k_\rho$ and $k_f$ are RBF kernels, the expectation is taken over the lower-layer GP, and $k_d$ is the Mat\'ern-$3/2$ discrepancy covariance. It tests whether a more flexible cross-layer relation improves over the linear MF-GP.}

    \item \emph{SF-GP benchmark} \textbf{[SF in figures]}: {A single-fidelity \gls{gp} radio-map benchmark that uses only sparse physical measurements and does not incorporate digital-twin-derived information in the prediction model.} For the mutual information-based and sum reliable rate-based measurement selection strategies, the digital-twin-derived mean and covariance functions are used.
    
    \item \rew{\emph{SF-RT benchmark} \textbf{[SF-RT in figures]}: {A single-fidelity \gls{gp} radio-map benchmark which follows the feature-based approach of \cite{GP_radio_map_5}.} For the mutual information-based and sum reliable rate-based measurement selection strategies, the digital-twin-derived mean and covariance functions are used.}
\end{itemize}

\begin{figure*}[t]
        \centering    \includegraphics[trim={0px 0px 0px 0px},clip,width=\linewidth]{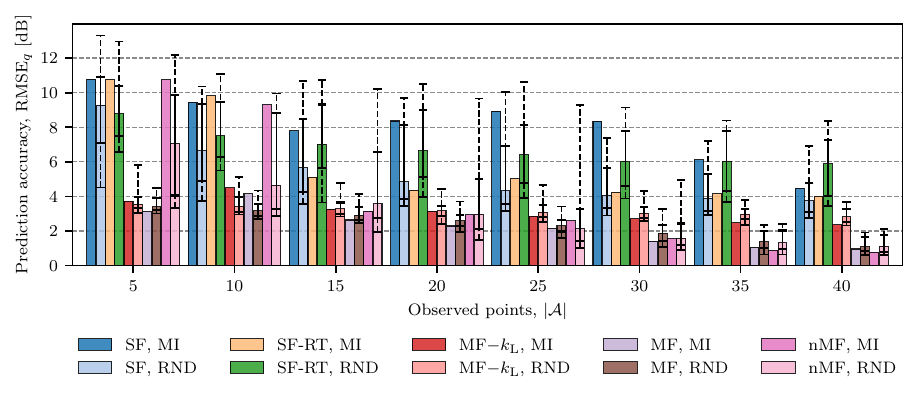}
    \caption{Comparison of the prediction models \rew{SF-GP, SF-RT, MF-GP$-k_{\mathrm{L}}$, MF-GP, and nMF-GP} under random selection and the mutual information based selection scheme in terms of the prediction accuracy, $\text{RMSE}_q$. \rew{All models share the selected locations for each probing strategy.} The solid error-bars indicate the 80\% confidence interval. The dashed error-bars span the maximum and minimum among the random draws.} 
    \label{fig:mean_error}
\end{figure*}

\subsubsection{Measurement-Selection Strategies}

To isolate the gains from measurement selection, we evaluate the prediction frameworks under three probing strategies:
\begin{itemize}
    \item \emph{Mutual information-based selection} \textbf{[MI in figures]}: The mutual-information strategy from Sec.~\ref{sec:Mutual_information_selection}, which selects probing locations to improve channel-statistic prediction by reducing uncertainty over the candidate region.

    \item \emph{Sum reliable rate-based selection} \textbf{[SR in figures]}: The task-specific strategy from Sec.~\ref{sec:reliable_rate_selection}, which selects probing locations by maximizing the pre-measurement reliable-rate utility surrogate.

    \item \emph{Random selection} \textbf{[RND in figures]}: {A uniform random sampling baseline. We conduct $100$ independent trials and report the median performance, with error bars indicating the 80\% confidence interval, as well as the maximum and minimum. We report the maximum and minimum across the random realization as non-deployable benchmarks, since they cannot be identified before measurements are collected.  This provides a reference for comparing the proposed strategies against favorable random probing sets.} 
\end{itemize}

{Finally, we use an oracle empirical-quantile benchmark for rate-selection evaluation. This benchmark assumes access to the empirical channel-power quantile $\widehat{p}_{\epsilon}(\vec{x})$ at each evaluated location and selects
\begin{align}
R_{\mathrm{oracle}}(\vec{x})
=
\log_2\!\left(
1+\frac{P_{\mathrm{tx}}\widehat{p}_{\epsilon}(\vec{x})}{\sigma_n^2}
\right).
\end{align}
The oracle rate is used as the reference for the rate-gap RMSE, while the network utility sum rate is evaluated directly from the selected rates and empirical outage probabilities. The oracle benchmark is not available in practice because it requires the empirical quantile at every evaluated location.}

\begin{figure*}[t]
    \centering
    \includegraphics[trim={0px 0px 0px 0px},clip,width=\linewidth]{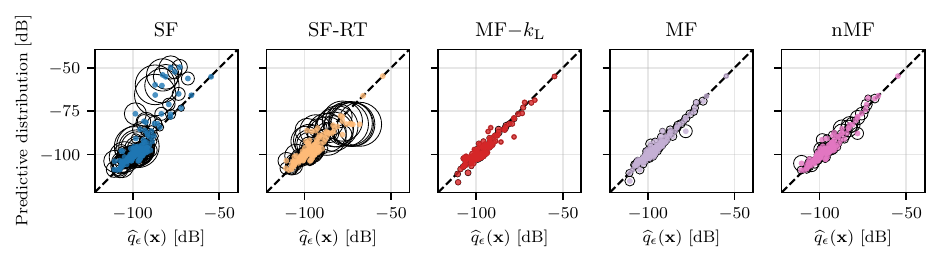}
    \caption{Illustration of the prediction distribution for $\abs{\mathcal{A}} = 20$, selected based on the mutual information criterion. Black circles are centered at the predictive mean $\mu\p{\vec{x}} = m_\text{U}^*\p{\vec{x}}$, and the circle radius equals the predictive standard deviation $\sigma\p{\vec{x}} = \sqrt{k_\text{U}^*\p{\vec{x},\vec{x}}}$. \rew{From left to right: SF-GP, SF-RT, MF-GP$-k_{\mathrm{L}}$, MF-GP, and nMF-GP.}}
    \label{fig: prediction_distribution}
\end{figure*}

\subsection{Implementation}
Implementation of the evaluated schemes is done with GPyTorch. Hyperparameter optimization selects the best solution out of 8 random initializations of the adam solver, with a learning rate of 0.05 and each random restart running for 1000 steps. Features and labels are normalized internally to be zero mean and have unit variance. For the multi-fidelity schemes, the label normalization factors are computed using the ray traced channel power log-quantiles and used to normalize the measurement data. \rew{For the single-fidelity schemes, the normalization is done using the observed measurement data}. For the features, \textit{space}, the normalization is done with respect to the euclidean length, such that the relative scale of the individual coordinates is preserved. \reww{We define $\veci{\mu}_\vec{x} = \abs{\mathcal{X}_\text{U}}^{-1} \sum_{i = 1}^{\abs{\mathcal{X}_\text{U}}} \vec{x}_i$, $\ell_i = \norm{\vec{x}_i - \veci{\mu}_\vec{x}}_2$, $\mu_\ell = \abs{\mathcal{X}_\text{U}}^{-1} \sum_{i = 1}^{\abs{\mathcal{X}_\text{U}}}  \ell_i$, and $\sigma_\ell^2 = \p{\abs{\mathcal{X}_\text{U}}-1} \sum_{i=1}^{\abs{\mathcal{X}_\text{U}}} \p{\ell_i - \mu_\ell}^2$, then the normalized feature $\hvec{x} = \p{\vec{x} - \veci{\mu}_\vec{x}} \sigma_\ell^{-1}$ is centered and the euclidean length has unit variance.} Sec. \ref{sec:hyperparameters} describes the kernel selection. For the evaluation of the rate-selection performance we target an outage probability of $\epsilon = 0.01$, with meta probability bound $\delta = 0.2$, under a transmit SNR of $P_\text{tx} \sigma^{-2}_n = 10^{14.4}$, which corresponds to a transmit power of 1 mW and a 1 kHz thermal noise bandwidth at room temperature.

\subsection{Quantile Prediction Accuracy}
\label{sec:prediction_quantiles}
Fig.~\ref{fig:mean_error} evaluates the channel-power log-quantile prediction error, $\mathrm{RMSE}_q$, over the unobserved locations $\mathcal{A}^{\mathrm{c}}$ as a function of the number of measurements $|\mathcal{A}|$. {We compare the proposed MF-GP \rew{with the benchmarks} under random and mutual information-based measurent selection.} The proposed MF-GP consistently improves over the SF-GP benchmark, with the largest gains observed under low measurement budgets. For example, at $|\mathcal{A}|=10$, MF-GP with mutual information-based selection reduces $\mathrm{RMSE}_q$ from approximately \rew{$9.5~\mathrm{dB}$ for the corresponding single-fidelity benchmarks, SF-GP and SF-RT,} to about $4~\mathrm{dB}$. \rew{The non-linear model, nMF-GP, shows a high variance across the random selections, and a information-based selection $\mathrm{RMSE}_q$ of about $9.5~\mathrm{dB}$.} This indicates that the uncalibrated environmental digital twin information provides useful low-fidelity spatial structure when only a few physical measurements are available.

\rew{The comparison with nMF-GP supports the sample efficiency of linear MF-GP at low measurement budgets, while the additional flexibility of nMF-GP may offer prediction gains as more measurements become available.}

Fig.~\ref{fig:mean_error} also shows the benefit of optimized measurement selection. For MF-GP, random selection can exhibit substantial variability, whereas mutual information-based selection provides more stable prediction performance for $\abs{\mathcal{A}}\geq 15$. Specifically, we observe that for $|\mathcal{A}|\geq 15$, the mutual information-based MF-GP error is close to the lower end of the random-selection performance range. This suggests that the lower-layer digital twin induced covariance can identify informative probing locations before physical measurements are collected, reducing sensitivity to unfavorable random sampling choices.

{Fig.~\reww{\ref{fig:mean_error}} highlights the contribution of the digital twin derived covariance function. Across the considered measurement budgets, the full MF-GP outperforms the MF-GP$-k_\text{L}$ benchmark, showing that $k_\text{L}$ carries useful spatial information beyond the digital twin derived mean. While the improvement is already visible in the sparse measurement regime, $\abs{\mathcal{A}}<15$, the advantage of the full MF-GP becomes more pronounced as the measurement budget increases, $\abs{\mathcal{A}}\geq 15$. This indicates that the covariance $k_\text{L}$ provides increasingly useful spatial structure for refining the high fidelity posterior. This behavior suggests that the mean function provides a strong low budget prior, while the digital twin derived covariance contributes additional gains as more physical measurements become available.}

Fig.~\ref{fig: prediction_distribution} provides a complementary view of the predictive distributions for $|\mathcal{A}|=20$ under mutual information-based selection. The predicted means are plotted against the empirical log-quantiles $\widehat{q}_\epsilon(\vec{x})$, with the dashed line corresponding to ideal prediction. The MF-GP predictions are tightly concentrated around the reference line, while the \rew{predictions of the single-fidelity schemes has larger deviations}. \rew{The MF-GP$-k_\text{L}$ scheme relies heavily on the ray traced mean function, with a weak discrepancy term. This produces low predictive variances, as is illustrated in the lack of standard-deviation circles.}

\subsection{Reliable Rate Selection}
\label{sec:reliable_rate_results}

\begin{figure}[!t]
    \centering
    \includegraphics[trim={0px 0px 0px 0px},clip,width=\linewidth]{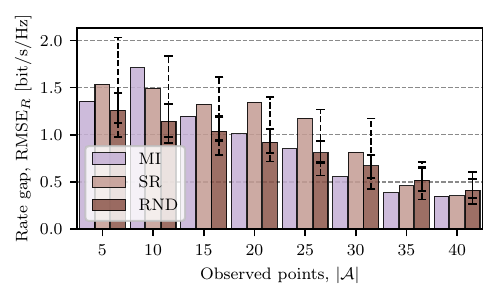}
    \caption{Comparison of the three selection strategies in terms of the rate gap $\text{RMSE}_R$ of the rate selection under the MF-GP model. The solid error-bars indicate the 80\% confidence interval. The dashed error-bars span the maximum and minimum among the random draws.}
    \label{fig:mean_error_selection_rate}
\end{figure}

\rew{Fig.~\ref{fig:mean_error_selection_rate} shows that rate-gap RMSE generally decreases with the measurement budget, but neither principled selection strategy dominates at every budget. At $|\mathcal{A}|=5$, mutual-information-based and sum reliable rate-based selection yield $1.36$ and $1.53$~bit/s/Hz, respectively. At $|\mathcal{A}|=10$, sum reliable rate-based selection improves the gap from $1.71$ to $1.49$~bit/s/Hz. At $|\mathcal{A}|=40$, the two strategies yield similar gaps of about $0.35$~bit/s/Hz. Rate-gap RMSE alone does not establish reliability because it weights rate overestimation and underestimation symmetrically.}

\begin{figure}[!t]
    \centering
    \includegraphics[trim={0px 0px 0px 0px},clip,width=\linewidth]{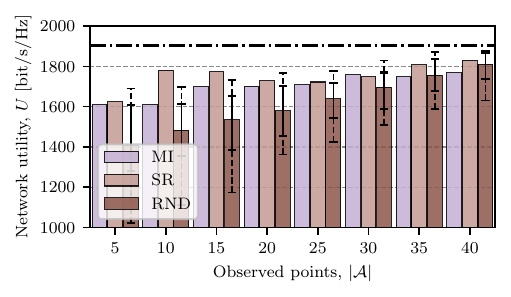}
    \caption{Comparison of the three selection strategies in terms of the network utility sum $U$ of the rate selection under the MF-GP model. The horizontal dashed line shows the network utility, $U$, given oracle rate selection,$R_\text{oracle}\p{\vec{x}}$. The solid error-bars indicate the 80\% confidence interval. The dashed error-bars span the maximum and minimum among the random draws.}
    \label{fig:mean_error_selection_rate_U}
\end{figure}

Fig.~\ref{fig:mean_error_selection_rate_U} shows the network utility sum $U$ for the proposed MF-GP model under mutual information-based selection, sum reliable rate-based selection, and random selection. {Unlike $\mathrm{RMSE}_R$, this metric accounts for reliability by assigning zero utility to locations where the empirical outage constraint is violated, i.e., where $\zeta(\vec{x})>\epsilon$.} 
\rew{As in the case of the rate gap RMSE, there is a general improvement in the utility with increasing number of measurements. Across the evaluated measurement budget range, the principled selection approaches both yield utilities which are close to the upper bound of the random point selection. At $\abs{\mathcal{A}}=10$, the sum reliable rate-based selection provides a $10\%$ and $20\%$ improvement with respect to the mutual-information based selection and the median of the random selection respectively. At higher measurement \reww{budgets}, the gap narrows, while the random selection still displays significant variability.}
These results indicate that optimizing measurement locations for the downstream rate-selection objective can improve system-level utility and reliability, due to the substantial variability across probing realizations observed under the random selection scheme.

\begin{figure}[!t]
    \centering
    \includegraphics[trim={0px 28px 0px 0px},clip,width=\linewidth]{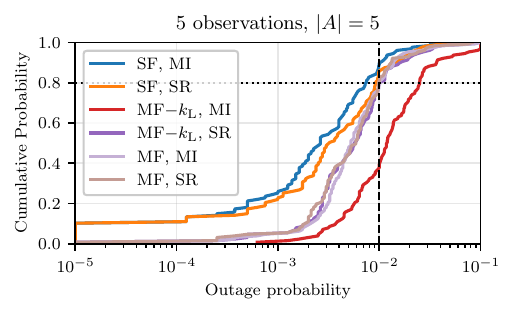}
    \includegraphics[trim={0px 28px 0px 0px},clip,width=\linewidth]{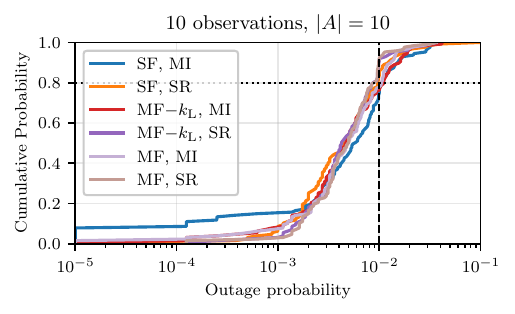}
    \includegraphics[width=\linewidth]{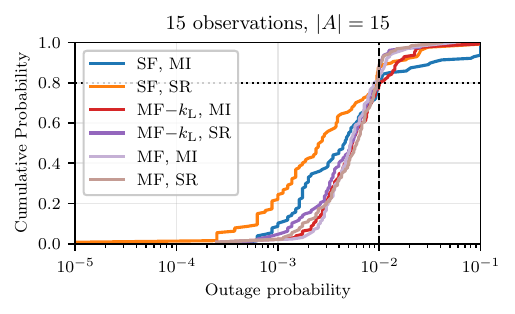}
    \caption{\glspl{cdf} of the empirical outage probability, $\hat{\zeta}\p{\vec{x}}$, for $\abs{\mathcal{A}}\in \{5, 10, 15\}$, with $\vec{x}$ uniformly distributed across $\mathcal{X}_\text{U}$. The black dotted lines indicate the target outage probability, $\epsilon$, and the meta-probability bound, $1-\delta$.}
    \label{fig:outageProbability}
\end{figure}

Fig.~\ref{fig:outageProbability} shows the CDFs of the {empirical outage probability $\hat{\zeta}(\vec{x})$} over the evaluated locations for sparse measurement budgets $\abs{\mathcal{A}}\in\{5,10,15\}$. The vertical dotted line indicates the target outage probability, $\epsilon=0.01$, and the horizontal dotted line indicates $1-\delta=0.8$. The empirical meta-probability target is satisfied when the CDF value at $\epsilon$ is at least $1-\delta$. We observe across the sampled $\abs{\mathcal{A}}$ that the MF-GP with sum reliable rate-based selection hits the reliability target, while pushing a more aggressive rate-selection, when compared to the MF-GP with mutual information-based selection. The MF-GP$-k_\text{L}$, lacking the digital twin derived covariance function, is either slightly too aggressive or slightly too defensive in the rate-selection, providing outage-probabilities that are either slightly higher or lower than the target $\epsilon$ at meta-probability $\delta$.

%% file: digital_twin.tex
A digital twin of the wireless propagation environment consists of two main components: a physical scene and a ray tracing engine. Ray tracing is performed using Sionna \cite{Sionna_Intro}. The physical scene contains the geometric layout of the environment and electromagnetic material properties assigned to the objects in the scene. The geometry is constructed from data obtained through the OpenStreetMap~\cite{OpenStreetMaps} API, which provides information about static elements such as buildings and roads. As a result, the generated scene does not include fine-grained objects such as vehicles, stairs, railings, street furniture, or vegetation. An illustration of the scene is shown in Fig.~\ref{fig:scenes}. {The resulting scene is therefore an approximate, uncalibrated representation of the propagation environment.}

As an alternative to calibrating the scene to the measurement campaign, we account for uncertainty in the material parameters by marginalizing over a prior distribution $p_{\beta}(\veci{\beta})$, where $\veci{\beta}$ denotes the vector of scene parameters. {We use diffuse but proper priors for the electromagnetic material parameters to reflect the uncalibrated setting and avoid imposing narrow assumptions on unknown material properties.} The geometry, cross-polarization factors, and relative permeabilities are fixed, with $\mu_{\mathrm{r}}=1$. Relative permittivities are drawn independently as $\varepsilon_{\mathrm{r},n}\sim\mathcal{U}(1.5,30)$, where $\varepsilon_{\mathrm{r}}=1.5$ corresponds to ceiling board and $\varepsilon_{\mathrm{r}}=30$ corresponds to wet ground \cite{ituP2040}. Scattering coefficients are drawn independently as $s_n\sim\mathcal{U}(0.2,0.8)$, corresponding to a scattered-power fraction between $0.2^2=0.04$ and $0.8^2=0.64$. \reww{Surface thicknesses} are drawn independently as $t_n\sim\mathcal{U}(0.1 \text{ m},0.6 \text{ m})$. For all scene realizations, the Lambertian scattering pattern \cite{Sionna_Intro} is used. {Each object \reww{$n$} is assigned one \reww{draw of the three} material parameters, \reww{$(\varepsilon_{\mathrm{r},n},s_n,t_n)$}, so large objects, such as the ground, are modeled as spatially uniform.}

\rew{The diffuse material prior $p_\beta(\veci{\beta})$ is deliberately chosen to make the lower-layer prior broad while retaining the spatial information induced by the scene geometry.
A narrow semantic material prior paired with approximate geometry can produce overconfident predictions that assign too little likelihood to the measured log-quantiles. Broad material sampling is therefore intended to produce a wide range of channel-statistic realizations, allowing the lower-layer GP to represent outcomes compatible with the physical environment. This choice admits physically unlikely material assignments. Receiver predictions nevertheless share the propagation geometry and scene parameters, preserving spatial dependence, and physical measurements correct the channel-statistic predictions through the upper-layer model.}

\rew{Extending $\veci{\beta}$ and $p_\beta(\veci{\beta})$ to include geometry uncertainty could permit narrower material priors by explicitly representing non-material sources of scene mismatch. These uncertainties would be propagated through the same lower-layer moment construction, with each sampled scene shared across receiver locations. Choosing and validating the extended prior remains future work.}

The scene is populated with a transmitter placed at a height of $1.15$ meters. \rew{Receivers are placed at positions matching the measurement locations in $\mathcal{X}_\text{U}$, ensuring that $\mathcal{X}_\text{U}\subseteq\mathcal{X}_\text{L}$.} In total, the scene is populated with $\abs{\mathcal{X}_\text{L}}=127$ receivers. The transmitter and all receivers are equipped with a single vertically polarized half-wavelength dipole.

Ray-traced channel estimates for the links between the transmitter and receivers are obtained by generating a realization of the material-parameter vector $\veci{\beta}$ and running the ray tracing algorithm. The ray tracer is configured to match the wideband measurement setup, with center frequency $6$ GHz, double-sided bandwidth $8$ GHz, frequency spacing $1$ MHz, and $N=8001$ frequency samples. \rew{The ray tracer launches $10^5$ rays from the source with a maximum saved-path budget of $2\times10^7$.} The digital twin maps a material-parameter vector $\veci{\beta}$ and receiver location $\vec{x}$ to a digital twin derived estimate of the channel-power log-quantile. Probing the digital twin over material realizations $\mathcal{B}$ and locations $\mathcal{X}_\text{L}$ yields the lower-layer observation matrix $\mat{Y}_\text{L}=f_\text{DT}\p{\mathcal{X}_\text{L},\mathcal{B}}+\mat{N}_\text{L}$, as described in Sec.~\ref{sec:lowerLayer}.

\begin{figure}
    \centering
    \includegraphics[width=\linewidth]{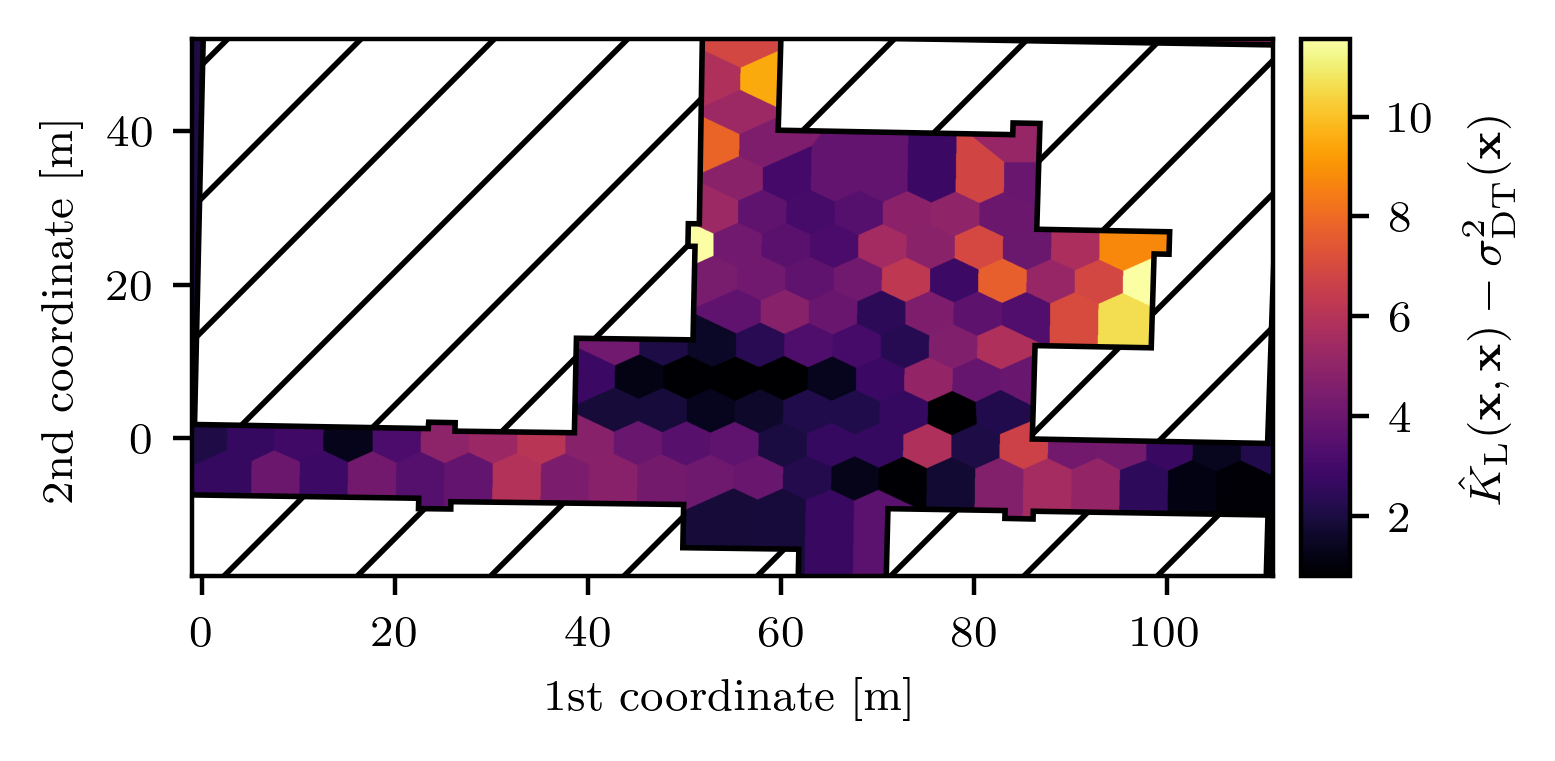}
    \caption{\rew{Estimated lower\reww{-}layer variance. The noise process variance, $\sigma^2_\text{DT}$ is estimated using 300 realizations of the ray\reww{-}tracing, with $\veci{\beta}$ kept constant. The covariance function is computed using $10^4$ $\veci{\beta}$-realizations with $\veci{\beta}$ being drawn according to $p_\beta\p{\veci{\beta}}$.}}
    \label{fig:noise_variance}
\end{figure} 

Fig.~\ref{fig:noise_variance} shows the estimated lower-layer marginal variance, $\hat{k}_\text{L}\p{\vec{x},\vec{x}}-\hat{\sigma}^2_\text{DT}\p{\vec{x}}$. The run-to-run ray tracing noise variance, $\sigma^2_\text{DT}\p{\cdot}$, is estimated using $300$ ray tracing realizations with $\veci{\beta}$ and receiver locations held fixed. The lower-layer mean and covariance estimates, $\hat{m}_\text{L}\p{\cdot}$ and $\hat{k}_\text{L}\p{\cdot,\cdot}$, are then computed according to \eqref{eq:lowerMeanEst} and \eqref{eq:lowerCovEst} using \rew{$\abs{\mathcal{B}}=10^4$} material-parameter realizations drawn from $p_\beta\p{\veci{\beta}}$. 

\begin{figure}[t]
    \centering
    \includegraphics[width=\linewidth]{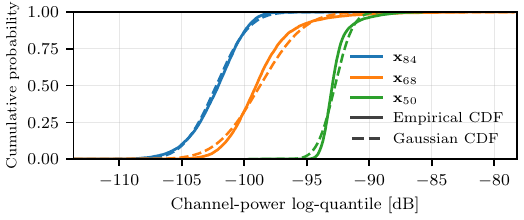}
    \caption{Marginal distributions of the channel power \reww{log-}quantile across the $\abs{\mathcal{B}}=10^4$ scene realizations at positions $\vec{x}_{84}$, $\vec{x}_{68}$, and $\vec{x}_{50}$, representing the median, the $90$th percentile, and the maximum error of the Gaussian moment\reww{-}matching respectively. \reww{As error, we use the Kolmogorov-Smirnov distance, being the maximum absolute vertical gap between the empirical CDF and the moment-matched Gaussian CDF.}}
    \label{fig:rt_marginal_comparison}
\end{figure}

\rew{Fig. \ref{fig:rt_marginal_comparison} shows empirical marginal CDFs of the raytraced channel-power log-quantile and the corresponding Gaussian moment-matched CDFs at a set of representative positions. The marginal distributions illustrate both agreement and departures from the Gaussian approximation.}

\rew{On an NVIDIA DGX Spark, Sionna path tracing requires a median of $0.26$~s per material realization. Our sequential implementation of \reww{an} empirical channel-power quantile extraction routine requires a median of $2.57$~s to run. Our code explicitly evaluates $H(\vec{x},f_k)=\sum_{p=1}^{P(\vec{x})}a_p(\vec{x})\e{-\mathrm{j}2\pi f_k\tau_p(\vec{x})}$ at every frequency before applying a NumPy quantile routine. The $10^4$-realization campaign, including frequency-response storage and construction of the lower-layer moments, required approximately $11$~h of effective wall-clock time.}